\documentclass{SCIS2026}

\usepackage{cleveref}
\usepackage{xcolor}
\usepackage{hyperref}
\usepackage[numbers,square]{natbib}
\usepackage{graphicx}
\usepackage{pifont}

\begin{document}

\ArticleType{RESEARCH PAPER}
\Year{2025}
\Month{January}
\Vol{68}
\No{1}
\DOI{}
\ArtNo{}
\ReceiveDate{}
\ReviseDate{}
\AcceptDate{}
\OnlineDate{}
\AuthorMark{}
\AuthorCitation{}

\title{D-FCGS$++$: Enhanced Feedforward Compression of Dynamic Gaussian Splatting for Streamable Free-Viewpoint Videos}{D-FCGS$++$: Enhanced Feedforward Compression of Dynamic Gaussian Splatting for Streamable Free-Viewpoint Videos}

\author[1]{Zhengxue Cheng}{{zxcheng@sjtu.edu.cn}}
\author[1]{Tingxi Chen}{}
\author[1]{Wenkang Zhang}{}
\author[1]{Li Song}{}
\author[1]{Wenjun Zhang}{}

\address[1]{School of Information Science and Electronic Engineering, Shanghai Jiao Tong University, 200240, China}

\abstract{
Dynamic 3D Gaussian Splatting (3DGS) has emerged as a powerful representation for high-fidelity free-viewpoint video (FVV). However, existing compression approaches tightly couple scene reconstruction with compression, demanding time-consuming, per-scene optimization that precludes zero-shot generalization and hinders scalable streaming. To overcome this limitation, we propose \textbf{D-FCGS++}, a novel feedforward compression framework that enables optimization-free, inter-frame coding for {Gaussian sequences with consistent point counts and point indices.}. Our pipeline systematically organizes dynamic sequences into a Group-of-Frames (GoF) structure and designs dedicated compression tools for the first frame ($I_0$), key frames ($I_{key}$), and predictive frames ($P$). To strictly preserve temporal point indexing, we explicitly decouple geometry from appearance during compression. Specifically, spatial position motions are losslessly encoded without neural processing, while dense attribute motions for $P$-frames are predictively compressed using a highly efficient neural autoencoder. Additionally, to gracefully handle emerging complex motions, we introduce an independent residual branch that isolates and merges unaligned new Gaussians just prior to rendering, boosting visual details at negligible cost. Extensive experiments across diverse datasets demonstrate that D-FCGS++ achieves a state-of-the-art rate-distortion trade-off. Notably, it delivers a significant $17\times$ reduction in overall storage on N3V dataset, without per-scene optimization compared to existing method 3DGStream, with isolated $P$-frame compression ratios exceeding $60\times$, all while maintaining comparable high-fidelity rendering. This highly efficient, scene-agnostic paradigm paves the way for practical, real-time streaming of immersive 4D scenes.}


\maketitle

\section{Introduction}

\begin{figure}[t]
  \centering
   \includegraphics[width=1\linewidth]{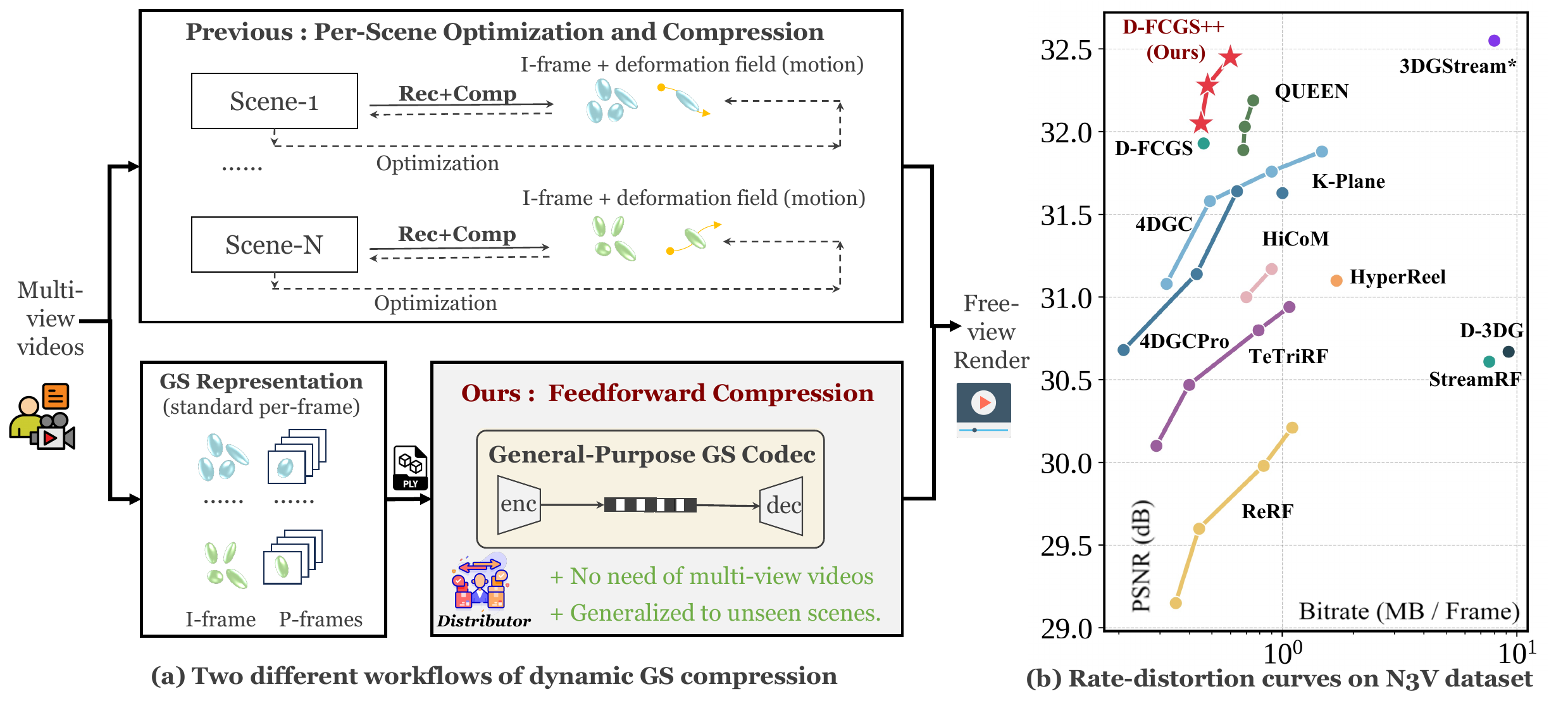}
   \caption{  \textbf{Left:} Two different workflows of dynamic GS optimization and compression, where our method is scene-agnostic and uses GS sequences to compress directly, without the raw multi-view videos.  \textbf{Right:} Rate-distortion performance on N3V dataset, showing that our D-FCGS++ achieves SOTA performance among existing approaches.}
   \label{fig:teaser}
\end{figure}

Free-viewpoint video (FVV) of dynamic scenes is a cornerstone of immersive media, yet building practical FVV systems remains challenging, as it demands efficient solutions for reconstruction, compression, transmission, and rendering. Recent advances of 3D Gaussian Splatting (3DGS) \cite{kerbl20233d} have revolutionized 3D scene representation, offering unparalleled rendering quality and real-time performance. Extending to 4D, dynamic forms of 3DGS \cite{yang2024deformable, wu20244d, li2024spacetime, yang2023real, sun20243dgstream} gradually garner attention. Analogous to the temporal expansion of images facilitated by videos, frame-by-frame 3D Gaussians can naturally serve as a temporal expansion of 3DGS, forming the basis for FVV. Based on this per-frame idea, 3DGStream \cite{sun20243dgstream} pioneers dynamic scene reconstruction via on-the-fly training, while subsequent works improve compression efficiency through techniques like rate-aware training \cite{hu20254dgcrateaware4dgaussian}, vector-quantized residuals \cite{girish2024queen}, static-dynamic decomposition \cite{wu2025swift4d}, and progressive streaming \cite{zheng20254dgcpro}.

In general, two different workflows exist for GS-based FVV systems, as illustrated in Fig.~\ref{fig:teaser}(a). The first is per-scene optimization and compression. Recent advances in dynamic 3DGS have enabled high-quality reconstruction of time-varying scenes, typically through per-scene optimization of a static Gaussian scaffold combined with a deformation field, achieving high rate-distortion performance. While effective for a single scene, this paradigm requires costly training for every new dynamic sequence and offers no mechanism for standardized bitrate adaptation or real-time streaming. Consequently, it is not suitable for large-scale or live FVV applications. The second workflow decouples the GS representation from compression. In practical scenarios, content generators and content distributors often belong to different entities, thus, distributors desire training-free compression algorithms with no need of massive multi-view videos. Therefore, developing efficient, scene-agnostic, and general-purpose compression schemes for 4D representations is highly desirable. For static scenes, FCGS~\cite{chen2024fast} has explored the solution. Our work focuses on this one-pass compression method, i.e. feedforward compression for dynamic 3D scenes.

In this work, we propose \textbf{D-FCGS++}, a novel and comprehensive feedforward compression framework for dynamic Gaussian Splatting. Our key insight is that massive spatial-temporal redundancies can be effectively resolved by standardizing the dynamic sequence and applying a strictly decoupled predictive coding pipeline. Specifically, we structure the sequence into a highly compact Anchor Frame ($I_0$) followed by a Group-of-Frames (GoF) format, comprising periodic Intra-coded Keyframes ($I_{key}$) and Predictive frames ($P$). To preserve strict temporal correspondence (point indexing), we explicitly decouple geometry from appearance attributes during inter-frame compression. The spatial position motions bypass neural processing and are losslessly compressed. Meanwhile, the dense feature motions are dynamically routed: $I_{key}$ frames reset temporal errors via a intra-frame codec, while $P$ frames are efficiently processed through a lightweight feedforward neural autoencoder. 
Furthermore, streaming per-frame trackers often spawn newly appearing Gaussians that lack temporal alignment. To accommodate this, we introduce an independent, isolated residual branch for newly added Gaussians. It directly compresses these unaligned points using spatial techniques and merges them exclusively prior to rendering, effectively compensating for emerging dynamic details at a negligible storage cost without disrupting the main sequence's point ordering.

Our D-FCGS++ is trained end-to-end on diverse dynamic GS sequences. Once trained, it serves as \textbf{a general-purpose inter-frame codec}, requiring no scene-specific optimization or access to multi-view images during zero-shot inference. Extensive experiments demonstrate that D-FCGS++ exhibits strong generalization across diverse scenes and achieves an unprecedented rate-distortion trade-off. Notably, it delivers a remarkable $17\times$ reduction in average frame size compared to 3DGStream~\cite{sun20243dgstream}, with isolated $P$-frame compression ratios frequently approaching $60\times$ while maintaining comparable visual fidelity. Our contributions can be summarized as follows: 
\begin{itemize}
\item We present \textbf{D-FCGS++}, a comprehensive feedforward compression framework for dynamic 3DGS that decouples reconstruction from compression, enabling zero-shot inter-frame coding of {Gaussian sequences with consistent point counts and point indices.}.
\item We propose a highly efficient sequence standardization a more structured GoF profile with $I_0$, $I_{key}$, $P$ frames and decoupled compression pipeline. By isolating position motions from attribute features, and differentiating $I_0$, $I_{key}$, and $P$ frames, we maximize compression efficiency while strictly preserving point-to-point correspondence. We further introduce an independent residual branch mechanism that gracefully handles unaligned emerging or newly added Gaussians, yielding considerable rendering quality improvements with marginal payload additions.
\item Extensive experimental results demonstrate the state-of-the-art compression performance of our proposed D-FCGS++, achieving a significant $17\times$ average compression ratio and over $60\times$ $P$-frame compression ratio compared to existing streaming methods, while maintaining the acceptable spatial and temporal fidelity. This paves the way for practical FVV streaming applications.
\end{itemize}

\section{Related Work}

\subsection{Static Gaussian Splatting Compression} 

3D Gaussian splatting has engendered a huge storage demand. To address this issue, multiple methods have been proposed, which can basically be divided into value-based and structure-based methods. The former approach involves the use of pruning \cite{fan2024lightgaussian, girish2024eagles, ali2024trimming} and masking \cite{lee2024compact, wang2024end} techniques to eliminate unimportant Gaussians within a scene, or employs vector quantization \cite{lee2024compact, niedermayr2024compressed, navaneet2023compact3d, wang2024end} and distillation \cite{fan2024lightgaussian} to reduce redundancy of Gaussians at the attribute level. The latter utilizes structural modeling techniques such as anchors \cite{lu2024scaffold, liu2024compgs}, tri-planes \cite{wu2024implicit, lee2025compression} and 2D grids \cite{morgenstern2024compact} to address the sparsity and unorganized nature of Gaussian Splatting. In conjunction with entropy models derived from learning-based image compression \cite{balle2016end, balle2018variational, minnen2018joint, cheng2020learned}, the reduction in both intra- and inter-Gaussian redundancy has been substantial \cite{chen2024hac,wang2024contextgs, chen2025hac++, zhan2025cat, liu2024hemgs}, achieving a significant compression rate.
While these approaches have achieved high R-D performance, it should be noted that all of them require per-scene optimization for compression on a given 3DGS, a process which can be time-consuming and less general. 

Beyond scene-optimized compression pipelines, recent advances explore feedforward Gaussian-Splatting compression \cite{chen2024fast,  huang2025hierarchical, yang2025hybridgs} that eliminates per-scene retraining. Once the training process is completed, the compression pipeline can be applied to any given GS without additional fine-tuning. For static 3DGS, FCGS~\cite{chen2024fast} achieves single-pass optimization-free compression via intra- and inter-Gaussian context models. AtlasLC~\cite{kim2026atlaslc} further proposes source-free, training-free compression for object-centric Gaussian assets without requiring original multi-view inputs. Saliency-guided primitive merging~\cite{bonn2026saliencymerge} compresses outputs from arbitrary feed-forward reconstruction by consolidating redundant Gaussian primitives according to visual importance. CodecSplat~\cite{yu2026codecsplat} embeds entropy coding within the Gaussian generation flow and compresses structured intermediate 2D features instead of irregular 3D primitives to pursue ultra-compact bitstreams. GenSplatCodec~\cite{ye2026gensplatcodec} introduces geometry-guided one-step generative decoding to restore fine details under low bit-rate constraints for static scenes.

\subsection{Dynamic Gaussian Splatting Reconstruction}

Dynamic Gaussian Splatting can be fundamentally defined as the combination of static 3D Gaussians and temporal motion. Based on the motion continuity in the time domain, the mapping form of motion and whether motion and 3D Gaussians are decoupled, it can be classified into three categories: (1) \textit{4D Gaussian}; (2) \textit{Deformation-field based Gaussian},  as well as (3) \textit{Per-Frame Gaussian}.

The first category is \textit{4D Gaussian} \cite{duan20244d, lee2024fully, yang2023real}, which extends the 3D Gaussian to a 4D representation, incorporating coupled spatial and temporal information. At each timestamp, it performs projection from 4D to 3D and then conducts 2D rendering with the 3DGS pipeline.
However, coupled spatial and temporal domains often struggle with varying resolutions, large movements and long video durations. Besides, compression-aware optimization is seldom considered for these methods, due to the difficulties to modeling the high-coupled attributes. 

The second category is \textit{Deformation field-based GS}. The methodology of decomposing 4D scenes into decoupled canonical field and deformation field forms the basis of these methods, including both \textit{3D Gaussian + Implicit Motion} \cite{wu20244d, yang2024deformable, huang2024sc, lu20243d, xu2024grid4d, wu2025swift4d} and \textit{3D Gaussian + Explicit Motion} \cite{li2024spacetime, katsumata2024compact, lin2024gaussian}. The canonical field formulates the base of the scene, which holds for a whole continuous period of time. The deformation field is used for position-to-motion solving, and the motion mapping can be implicit (Hexplane + MLP \cite{wu20244d}, MLP \cite{yang2024deformable},  4D Hashgrid + MLP \cite{xu2024grid4d}, etc.) or explicit (RBF \cite{li2024spacetime}, Polynomial \cite{li2024spacetime, katsumata2024compact, lin2024gaussian}, Fourier Series \cite{katsumata2024compact, lin2024gaussian}).

The third category is \textit{Per-Frame Gaussian} methods \cite{luiten2024dynamic, sun20243dgstream, guo2024motion, liu2024dynamics, he2024s4d, zheng20254dgcpro, gao2024hicom, girish2024queen, wang2024v,  hu20254dgcrateaware4dgaussian}. They model 4D scenes iteratively and adapt changes frame by frame, which are naturally friendly to video streaming. Specifically, the first frame is reconstructed with 3DGS for a static initialization. Subsequent frames are then subjected to a refinement of the geometry parameters of the Gaussians, ensuring a seamless adaptation to the evolving scene. D-3DGS \cite{luiten2024dynamic} represents a pioneering endeavor in this direction. It optimizes simplified 3DGs and is effective for multi-view dynamic scenes with long-term motions, but presents excessive memory consumption. 3DGStream \cite{sun20243dgstream} introduces a more efficient framework that leverages Instant-NGP \cite{muller2022instant} as a motion predictor for each frame, drastically reducing the training time and storage requirements. It also introduces additional Gaussians as residuals to handle invisible objects in previous frames. Our paper focuses on the \textit{Per-Frame Gaussian} and seeks to implement a universal inter-frame codec for Gaussian frames.

\subsection{Dynamic Gaussian Splatting Compression}

Recent approaches for dynamic Gaussian compression have involved the migration of static methods. For the former three categories of dynamic Gaussian Splatting, value-based \cite{zhang2024mega, javed2024temporally, wu2025swift4d, lee2024compact} and structure-based \cite{cho20244d, kwak2025modec} methods have been explored. MEGA \cite{zhang2024mega}
makes use of color decomposition for compact representation and introduces opacity-based entropy loss for sparse opacity. TC3DGS \cite{javed2024temporally} prunes Gaussians based on temporal relevance and employs gradient-based mixed-precision quantization to Gaussian parameters. C-3DGS \cite{lee2024compact} extends learnable masking and vector quantization to STG \cite{li2024spacetime}, achieving parametric-efficient enhancements. Apart from these value-based methods, structure-based 4D Scaffold GS \cite{cho20244d} applies 3D scaffolding to 4D space and leverages sparse 4D grid-aligned anchors to reconstruct and compress dynamic scenes. MoDec-GS \cite{kwak2025modec} also uses scaffold anchors for 4D modelling but captures motion in a coarse-to-fine way. The above methods are trained on the whole video sequence, not suitable for per-frame reconstruction and inherit defects in dynamic GS of related types.

With regard to \textit{Per-Frame Gaussian}, compact representation \cite{gao2024hicom, girish2024queen, hu20254dgcrateaware4dgaussian} has also been exploited. HiCoM \cite{gao2024hicom} employs compact hierarchical coherent motion for frame-by-frame adaptation, which leverages local consistency of Gaussians for motion learning. QUEEN \cite{girish2024queen} uses a learned latent-decoder for the effective quantization of attribute residuals, and a learned gating module for the sparsification of position residuals. 4DGC \cite{hu20254dgcrateaware4dgaussian} instills rate-aware training into frame reconstruction, achieving decent compression. 
{4DGCPro \cite{zheng20254dgcpro}} explores a hierarchical 4DGS compression framework, enabling flexible quality levels and multiple bitrates within a single model. However, all of these approaches still fundamentally couple the processes of scene reconstruction and compression, inherently relying on time-consuming per-scene optimization and strict hyper-parameter tuning. 
Recent work~\cite{streamableFCGS} extends FCGS to a streamable setting which eliminates redundant temporal information, demonstrating its strong potential for compressing streamable 3DGS sequences. Based on the above approaches, our D-FCGS++ builds a full GoF hierarchy with anchor frame \(I_0\), periodic key-frames \(I_{key}\) and predictive P-frames, explicitly decouples geometry and appearance motion residuals, and introduces an isolated residual branch to handle newly-emerged Gaussians for streamable free-viewpoint videos.

\section{Proposed Method: D-FCGS++}
\label{sec:method}

\subsection{Preliminary: 3DGS}

Our feedforward compression method takes standard frame-wise 3DGS sequences as the input. Within a given frame, each Gaussian primitive is characterized by: (1) \textbf{geometry parameters} comprising the center position $\boldsymbol{p} \in \mathbb{R}^3$, and (2) \textbf{attribute features} (denoted as $\boldsymbol{f}$) comprising the covariance matrix $\boldsymbol{\Sigma}$, opacity $o \in \mathbb{R}^1$, and Spherical Harmonics (SH) color coefficients $\boldsymbol{c} \in \mathbb{R}^{45}$. The covariance matrix $\boldsymbol{\Sigma}$ is factorized into a scaling vector $\boldsymbol{s} \in \mathbb{R}^3$ and a rotation quaternion $\boldsymbol{q} \in \mathbb{R}^4$. 
The spatial influence of a Gaussian primitive is defined as:
\begin{equation}
  G(\boldsymbol{x}) = e^{-\frac{1}{2}(\boldsymbol{x} - \boldsymbol{p})^T \boldsymbol{\Sigma}^{-1} (\boldsymbol{x} - \boldsymbol{p})}, 
\end{equation}
where $\boldsymbol{x} \in \mathbb{R}^3$ is any random 3D location within the scene. 
By utilizing a differentiable tile-based rasterizer, 3D Gaussians are projected onto a 2D plane. Training is supervised by comparing the rendered images against the ground truth multi-view images using a composite loss $L_{\text{render}}$, which combines D-SSIM and $L_1$ distances.

\begin{figure*}[t]
  \centering
   \includegraphics[width=0.92\linewidth]{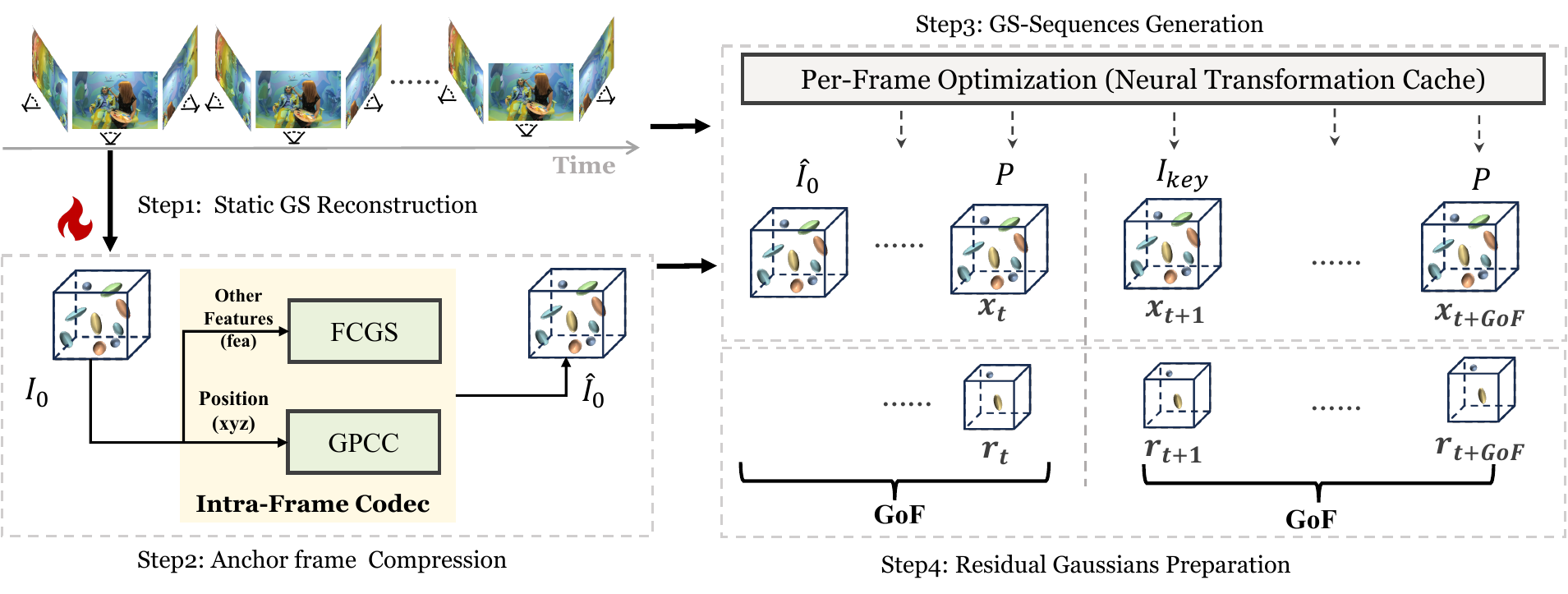}
   \caption{\textbf{Data Preparation Pipeline.} Dynamic 3DGS is standardized into a structured sequence, consisting of anchor frames $I_0$, key frames $I_{key}$ and predictive frames $P$ (denoting as $x_t$) using a Group of Frames (GoF) setting, while newly appearing Gaussians $r_t$ are also prepared as an additional path.}
   \label{fig:data}
\end{figure*}

\subsection{Group-of-Frames Sequence Standardization}
\label{subsec:data_preparation}

A feedforward temporal codec critically relies on stable one-to-one correspondence across frames. Instead of performing complex heuristic tracking during compression, we standardize GS sequences into a Group-of-Frames (GoF) structure (default length $L=10$). The entire sequence is partitioned into three frame types:

\begin{itemize}
\item {\textbf{Anchor Frame $I_0$.}} $I_0$ is the first frame of the entire sequence and can be compressed independently. The anchor frame provides reference information for the whole scene.

\item {\textbf{Key frames $I_{key}$.}} $I_{key}$ is the first frame of each GoF after the first GoF. Key frames are inserted periodically to prevent error accumulation across long sequences, especially those with large motion.

\item {\textbf{Predictive Frames $P$.}} $P$ frames are the remaining frames within each GoF (i.e., all frames other than  $I_0$ and $I_{key}$), designed to fully exploit temporal redundancy between consecutive frames. They are coded with reference to previously decoded frames to achieve a high compression ratio.

\end{itemize}

{It is important to clarify the frame dependency semantics in our GoF structure. Our \(I_{key}\) frames act as error-reset frames for mitigating temporal error accumulation, and they are not fully self-contained intra frames. Decoding an \(I_{key}\) still relies on the decoded output from the preceding GoF, since positional motion residuals are computed relative to prior frame states. Full random-access can be realized by inserting additional fully-independent anchor frames \(I_0\); however, inserting additional anchor frames requires retraining the scene via 3DGStream or other optimization-based methods. }
As illustrated in Fig.~\ref{fig:data}, the detailed data preparation stage consists of four steps. 

\noindent \textbf{Step1: Static GS Reconstruction.} The quality of $I_0$ largely determines the quality baseline of the entire sequences. We follow the 3DGStream~\cite{sun20243dgstream} pipeline and perform static 3DGS reconstruction to obtain the raw initial frame $I_0$.

\noindent \textbf{Step2: Anchor Frame Compression.} To minimize the storage footprint of this anchor, we compress $I_0$ and decompress into a base frame $\hat{I}_0$. Since the physical point order is not yet strictly required at this stage, we compress the positions using Geometry Point Cloud Compression (GPCC) for high coding efficiency, while the attributes are compressed via the spatial FCGS network~\cite{chen2024fast}. We denote this process as Intra-Codec.

\noindent \textbf{Step3: GS-Sequences Generation.} We use the \textit{decompressed} anchor $\hat{I}_0$ as the static initialization for a dynamic per-frame tracker to reconstruct the subsequent frames. Crucially, the tracker is constrained to only update the attributes and coordinates of existing primitives, without adding or pruning points. This protocol yields a standardized sequence $\mathcal{S}=\{\boldsymbol{x}_0,\boldsymbol{x}_1,\dots,\boldsymbol{x}_{t}\}$ where $t$ denotes the frame index. All $\boldsymbol{x}_t$ have the same point count and the physical index of each Gaussian is perfectly preserved, establishing an implicit temporal correspondence for the further motion calculation.

\noindent \textbf{Step4: Residual Gaussians Preparation.} Streaming modeling approaches, such as 3DGStream~\cite{sun20243dgstream}, typically employ a dual-stage per-frame optimization strategy. After updating the temporally consistent main point cloud, they execute additional optimization steps to spawn a supplementary set of new Gaussians, referred to as the \textit{Residual Path} $\{\boldsymbol{r}_1,\dots,\boldsymbol{r}_{t}\}$. This additional part is originally designed to be merged with the main Gaussians  $\boldsymbol{x}_t$ to compensate for emerging details to achieve higher final rendering fidelity. In our pipeline, we preserve these per-frame additional point clouds for subsequent use. Importantly, because these additional parts lack point-to-point correspondence, they are strictly excluded from our inter-frame motion compression pipeline.

\begin{figure*}[t]
  \centering
   \includegraphics[width=1\linewidth]{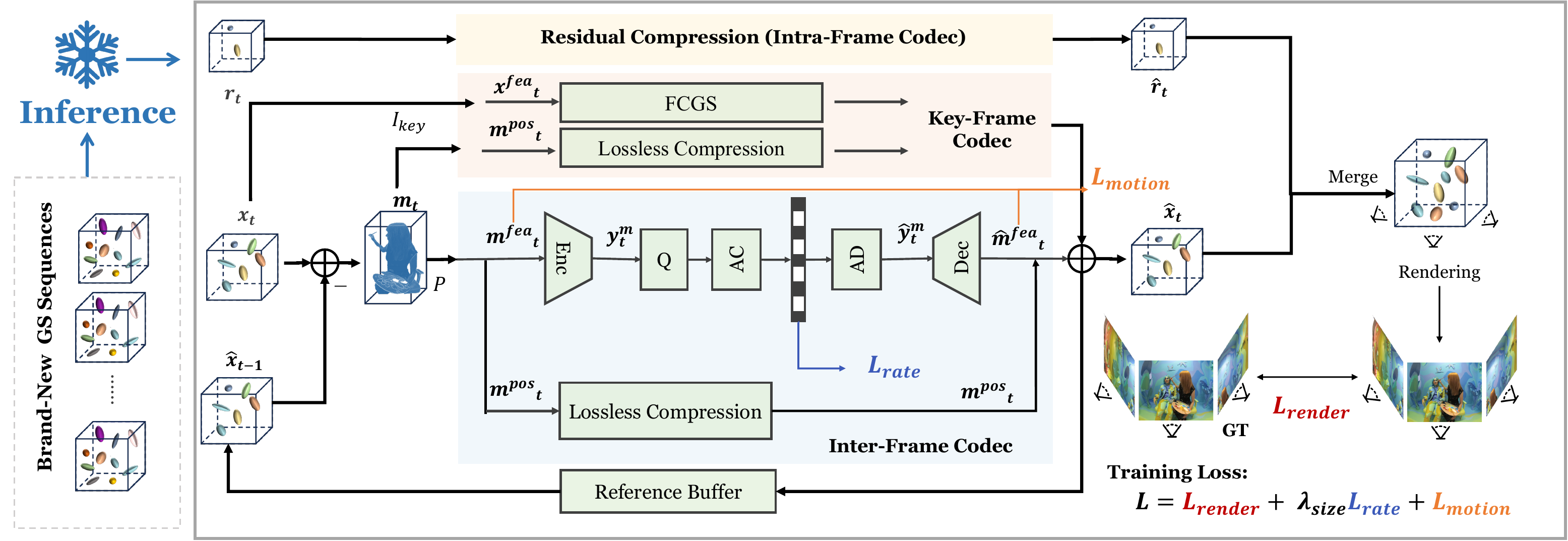}
   \caption{\textbf{Overview of our proposed method D-FCGS++.} 
   Our feedforward pipeline processes GoF-based sequential GS frames and designs different coding techniques according to the types of different frame: (1) For $I_{key}$ frames, FCGS and ZSTD are adopted to maintain the high-fidelity; (2) For $P$ frames, the network compresses the motions of $P$-frames via a neural autoencoder for high coding efficiency, jointly supervised by a rendering loss ($L_{render}$) on the motion-compensated reconstructed frames, a bit-rate loss ($L_{rate}$) on the latents and a motion loss ($L_{motion}$) between raw motion and predicted motions; (3) For residual path, intra-frame codec is adopted. Once trained with rate-distortion loss, D-FCGS++ can infer on brand-new GS sequences in a zero-shot manner.}
   \label{fig:overview}
\end{figure*}

\subsection{Decoupled Inter-Frame Motion Compression}
\label{subsec:motion_compression}

As illustrated in Fig.~\ref{fig:overview}, our D-FCGS++ framework introduces a decoupled and feedforward compression paradigm for dynamic Gaussian Splatting sequences. Since $I_0$ is already optimally compressed and decompressed during the data preparation stage, its bitstream is directly transmitted, and the decompressed Gaussian is loaded into the reference buffer without undergoing any further process. Then we design inter-frame coding tools for the current GS frame $\boldsymbol{x}_t$ and residual Gaussians $\boldsymbol{r}_t$. 

Specifically, given the current frame $\boldsymbol{x}_t$ and the reference frame $\hat{\boldsymbol{x}}_{t-1}$ from the decoding buffer, we compute the explicit point-wise motion information  $\boldsymbol{m}_t$. 
We empirically observe that positions ($xyz$) are exceptionally sensitive to quantization and even minor errors cause severe rendering artifacts. Therefore, unlike D-FCGS, we propose to apply purely lossless coding techniques to prevent coordinate quantization errors to preserve point indexing between consecutive frames. For the remaining high-dimensional appearance and affine attributes, we employ the neural network-based feature compressors for high coding efficiency. Then we decouple $\boldsymbol{m}_t$ as two parts: 
\begin{equation}
    \begin{aligned}
    \boldsymbol{m}^{pos}_t &= \boldsymbol{x}^{xyz}_t - \hat{\boldsymbol{x}}^{xyz}_{t-1} \\
    \boldsymbol{m}^{fea}_t &= \boldsymbol{x}^{fea}_t - \hat{\boldsymbol{x}}^{fea}_{t-1}
    \end{aligned}
\end{equation}
where $xyz$ means position and $fea$ means other features. Compression proceeds according to frame type:

\noindent{\textbf{Key-Frame Codec.}}  
For key frames $I_{key}$, the motion of positions $\boldsymbol{m}^{pos}_t$ is losslessly compressed using the Zstandard (ZSTD) algorithm. Meanwhile, other features $\boldsymbol{x}^{fea}_t$ are compressed utilizing the FCGS network, to compress the spatial redundancy. Notably, unlike the anchor frame $I_0$, the position compression here is applied exclusively to the inter-frame motion $\boldsymbol{m}^{pos}_t$  rather than the absolute spatial coordinates.

\noindent{\textbf{Inter-Frame Codec.}} 
For subsequent $P$ frames within each GoF, geometric fidelity and strict point ordering are similarly maintained by compressing the position motion $\boldsymbol{m}^{pos}_t$ via ZSTD. However, to achieve high compression efficiency for other features, the motion tensor $\boldsymbol{m}^{fea}_t$ is fed into our lightweight feedforward Motion Encoder, which is parameterized by stacked Multi-Layer Perceptrons (MLPs), to extract a compact latent representation $\boldsymbol{y}_t^m$. The channel capacity of this latent bottleneck is strictly governed by the dimension parameter \textit{dim}. To enable differentiable training, we simulate quantization with additive uniform noise $\mathcal{U}(-\frac{q'}{2}, \frac{q'}{2})$. During inference, standard rounding to the step size $q'$ is applied to obtain the quantized latents $\hat{\boldsymbol{y}}_t^m$. 

\begin{equation}
    \begin{aligned}
    \boldsymbol{\hat{y}^m_t} =Q(\boldsymbol{y^m_t}) 
    & = \boldsymbol{y^m_t} + \mathcal{U}(-\frac{q'}{2}, \frac{q'}{2}),  \text{ for training} \\
    & = Round(\frac{\boldsymbol{y^m_t}}{q'}) \cdot q', \text{ for testing} \\
    \end{aligned}
\end{equation}

According to Shannon's theory \cite{shannon1948mathematical}, the cross-entropy between the estimated and true latent distributions provides a tight lower bound on the achievable bitrate:
\begin{equation}
    R(\boldsymbol{\hat{y}^m_t}) \ge \mathbb{E}_{\boldsymbol{\hat{y}^m_t} \sim q_{\boldsymbol{\hat{y}^m_t}}}[-\log _2p_{\boldsymbol{\hat{y}^m_t}}(\boldsymbol{\hat{y}^m_t})],
\end{equation}
where $p_{\boldsymbol{\hat{y}^m_t}}$ and $q_{\boldsymbol{\hat{y}^m_t}}$ are respectively estimated and true probability mass functions (PMFs) of the quantized latent codes $\boldsymbol{\hat{y}^m_t}$. Since arithmetic coding can achieve a bitrate close to this bound, our goal is to devise an entropy model that accurately estimates $p_{\boldsymbol{\hat{y}^m_t}}$. In this work, we have compared different entropy model designs, including widely-used hyper-priors and factorized prior in the experimental results. After estimating the probability mass function, an Arithmetic Coder (AC) then uses this distribution to compress the latents into a bitstream, bounded by the Shannon cross-entropy loss $L_{\text{rate}}$, defined as:
\begin{equation}
    L_{\text{rate}} = \frac{1}{N} \sum_{i=1}^{N} (-\log_2( p(\hat{\boldsymbol{y}}^m_{t, i})))
\end{equation}
where $N$ is the total number of Gaussian primitives. On the decoder side, the target frame is explicitly reconstructed in a single pass. First, the position motions are lossless decompressed via ZSTD and added to the reference. Concurrently, the attribute bitstream is decoded via Arithmetic Decoder (AD) and the symmetric MLP-based motion decoder to reconstruct the feature motions $\hat{\boldsymbol{m}}^{fea}_t$.

\noindent{\textbf{Residual Compression.}} 
For every $I_{key}$ and $P$ frame, the additional Gaussians $\boldsymbol{r}_t$ are  further processed as an entirely separate branch. We directly compress $\boldsymbol{r}_t$ using the same strategy as the first frame's preprocessing (i.e. Intra-frame codec) : GPCC for spatial positions and FCGS for other attributes. On the decoder side, after decompression, this residual part ($\hat{\boldsymbol{r}}_{t}$) is explicitly merged with the current frame's decoded ($\hat{\boldsymbol{x}}_{t}$) just prior to rendering. This guarantees enhanced visual quality without disrupting the strict point ordering of the main sequence.

\subsection{Training and Zero-Shot Inference}
\label{subsec:training}

\noindent{\textbf{End-to-End Training.}} 
During training, optimization is strictly limited to the Motion Encoder and Motion Decoder modules of the $P$-frame branch. It is important to note that algorithms like FCGS and ZSTD are designed exclusively to further compress the bitstream size during inference; since they do not involve network parameter updates, they are entirely bypassed during training. Instead, the network directly uses the attribute motions obtained from the data preparation stage to perform forward passes. To ensure robust temporal generalization, the model is trained jointly across multiple scene datasets by sampling temporal clips of 10 consecutive frames at a time. Because the geometry motions $\boldsymbol{p}_t$ are handled losslessly outside the network, the learning process strictly focuses on compressing the dense appearance attributes. The composite loss is defined as:
\begin{equation}
L = L_{\text{render}} + \lambda_{\text{size}} L_{\text{rate}} + L_{\text{motion}},
\end{equation}
where $L_{\text{render}}$ measures the photometric discrepancy (D-SSIM and $L_1$) between the rendered images and ground truth, $\lambda_{\text{size}}$ balances the rate-distortion trade-off, and $L_{\text{motion}}$ is an explicit Mean Squared Error (MSE) supervision between the raw motion of features $\boldsymbol{m}^{fea}_t$ and the network outputs $\hat{\boldsymbol{m}}^{fea}_t$ to stabilize convergence, i.e.
\begin{equation}
    L_{\text{motion}} = ||\boldsymbol{m}^{fea}_t - \hat{\boldsymbol{m}}^{fea}_t ||^{2}
\end{equation}

\noindent{\textbf{Zero-Shot Inference.}} 
During inference, the pre-trained D-FCGS++ functions as a universal codec. Unseen sequences generated under the baseline protocol are dynamically routed. The encoder bypasses geometry processing directly to ZSTD while streamlining other features through the arithmetic coder (AC) or FCGS branches based on whether the frame type is key frame or predictive frame. This compression pipleline circumvents per-scene optimization or the need for multi-view ground truth at deployment, paving the way for FVV streaming.

\section{Experiments}

\begin{table}[tb]
    \footnotesize
    \centering
    \caption{
    { Quantitative results on N3V \cite{li2022neural} dataset, averaged over 300 frames across six scenes. $\star$ denotes results reproduced by our implementation with the same input. \textbf{Bold} and \underline{underlined} values indicate the best and second-best performance, respectively.
    }}
        \begin{tabular}{l| llll |c|c}
            \toprule
             \textbf{Method} & \begin{tabular}[c]{@{}c@{}}\textbf{PSNR} \textbf{(dB)} $\uparrow$\end{tabular} & \textbf{SSIM} $\uparrow$ 
             & \begin{tabular}[c]{@{}c@{}}\textbf{Size} \textbf{(MB)} $\downarrow$\end{tabular} & \begin{tabular}[c]{@{}c@{}}\textbf{Render} \textbf{(FPS)} $\uparrow$\end{tabular} & \textbf{Streamable} & \begin{tabular}[c]{@{}c@{}}\textbf{Feedforward}\\ \textbf{Compression}\end{tabular} \\
            \midrule
            
            K-Planes\cite{fridovich2023k} & 31.63 & 0.920 & 1.00 & 0.15 & \ding{55} & \ding{55} \\ 
            HyperReel\cite{attal2023hyperreel} & 31.10 & 0.931 & 1.70 & 16.7 & \ding{55} & \ding{55} \\ 
            NeRFPlayer\cite{song2023nerfplayer} & 30.69 & 0.931 & 18.40 & 0.05 & \ding{51} & \ding{55} \\ 
            StreamRF\cite{li2022streaming} & 30.61 & 0.930 & 7.60 & 8.3 & \ding{51} & \ding{55} \\ 
            ReRF\cite{wang2023neural} & 29.71 & 0.918 & 0.77 & 2.0 & \ding{51} & \ding{55} \\ 
            TeTriRF\cite{wu2024tetrirf} & 30.65 & 0.931 & 0.76 & 2.7 & \ding{51} & \ding{55} \\ 
            D-3DG\cite{luiten2024dynamic} & 30.67 & 0.931 & 9.20 & \textbf{460} & \ding{51} & \ding{55} \\ 
            HiCoM\cite{gao2024hicom} & 31.17 & - & 0.70 & \underline{274} & \ding{51} & \ding{55} \\ 
            QUEEN-S ~\cite{girish2024queen} &31.89 & 0.945 & 0.68 & 345 & \ding{51} & \ding{55} \\
            QUEEN-L ~\cite{girish2024queen} &32.19   & 0.946  &0.75 &248 & \ding{51} &\ding{55} \\
            4DGC~\cite{hu20254dgcrateaware4dgaussian}  & 31.58 & 0.943 & 0.49 & 168 & \ding{51} & \ding{55} \\ 
            4DGCPro-M~\cite{zheng20254dgcpro} & 31.14 & 0.938 & 0.43 & 52 & \ding{51} & \ding{55} \\
            4DGCPro-H~\cite{zheng20254dgcpro} & 31.64 & 0.944 & 0.64 & 52 & \ding{51} & \ding{55} 
            \\
            3DGStream$^\star$\cite{sun20243dgstream} 
            & \textbf{32.55} {\color{red} (-0.0)}  
            & \textbf{0.954} 
            & 8.01 {\color{blue} \footnotesize ($1.0\times$)}
            & 215 & \ding{51} & \ding{55} 
            \\
            D-FCGS~\cite{zhang2025d} & 31.91 & 0.952 & \textbf{0.46}  & 215 & \ding{51} & \ding{51} 
            \\ 
            Frame-wise FCGS 
            & 32.00  {\color{red} (-0.55)}  
            & 0.952 
            & 2.27 {\color{blue} \footnotesize ($3.5\times$)}
            &  215 
            & \ding{51} 
            & \ding{51} 
            \\
            Frame-wise GPCC 
            & 32.35  {\color{red} (-0.20)}  
            & 0.954 
            & 32.17 {\color{blue} \footnotesize ($0.25\times$)}
            & 215 
            & \ding{51} 
            & \ding{51} 
            \\
            Inter-frame ZSTD 
            & 32.55 {\color{red} (-0.0)}  
            & 0.954 
            & 5.94 {\color{blue} \footnotesize ($1.3\times$)}
            & 215 
            &\ding{51}  
            &\ding{51} 
            \\
            
            \textbf{D-FCGS++-L}  &32.05 {\color{red} (-0.50)} &0.952&\textbf{0.46} {\color{blue} \footnotesize ($17.4\times$)}  &215 & \ding{51} & \ding{51}\\
            \textbf{D-FCGS++-M} & 32.28 {\color{red} (-0.27)}  &\underline{0.953}& \underline{0.48} {\color{blue} \footnotesize ($16.7\times$)}  & 215 & \ding{51} & \ding{51} \\
            \textbf{D-FCGS++-H} & \underline{32.45} {\color{red} (-0.10)}  &\underline{0.953}& 0.60 {\color{blue} \footnotesize ($13.4\times$)} & 215& \ding{51} & \ding{51} \\
            \bottomrule
        \end{tabular}

    \label{tab:n3v_result}
\end{table}

\begin{table}[tb]
    \footnotesize
    \centering
    \caption{Quantitative results on the \textit{stepin} scene from MeetRoom \cite{li2022streaming} dataset, averaged over 300 frames. \textbf{Bold} and \underline{underlined} values indicate the best and second-best performance, respectively.}
    \begin{tabular}{l|llll}
        \toprule 
        \textbf{Method} & \textbf{PSNR (dB)} $\uparrow$ & \textbf{SSIM} $\uparrow$ & \textbf{Size} (MB) $\downarrow$ & \textbf{Render (FPS)} $\uparrow$ \\ 
        \midrule
        StreamRF \cite{li2022streaming}& 26.71 & 0.913 & 8.23 & 10  \\ 
        ReRF \cite{wang2023neural}& 26.43 & 0.911 & 0.63 & 2.9 \\ 
        TeTriRF \cite{wu2024tetrirf}& 27.37 & 0.917 & 0.61 & 3.8  \\ 
        3DGStream* \cite{sun20243dgstream}& \textbf{30.26}& \textbf{0.950}& 7.81& \textbf{288} \\ 
        HiCoM \cite{gao2024hicom}& 29.61 & - & 0.40& \underline{284} \\ 
        4DGC \cite{hu20254dgcrateaware4dgaussian}& 28.08 & 0.922 & 0.42 & 213 \\ 
        D-FCGS\cite{zhang2025d} & 29.85& 0.937& \textbf{0.089}& \textbf{288} \\
        \textbf{D-FCGS++-H} & \underline{30.15} {\color{red} (-0.11)}  & \underline{0.940} & \underline{0.288} {\color{blue} ($27\times$)}  & \textbf{288} \\ 
        \bottomrule
    \end{tabular}
    \label{tab:meetroom_result}
    \vspace{-1em}
\end{table}

\subsection{Experimental Setup}
\label{sec:exp}

\noindent{\textbf{Datasets Details.}} 
We derive sequential Gaussian frames from six multi-view video datasets, encompassing diverse indoor, outdoor, high-dynamic, and detail-rich scenes:
\begin{itemize}
    \item \textit{N3V} \cite{li2022neural}: Six dynamic indoor scenes with approximately 20 views, featuring varying illumination, view-dependent effects, and intricate details. They are captured by a multi-view system with 19-21 cameras at a resolution of 2704$\times$2028 and 30~FPS.
    \item \textit{MeetRoom} \cite{li2022streaming}: Four indoor scenes captured using 13 synchronized Azure Kinect cameras at a resolution of 1280$\times$720.
    \item \textit{WideRange4D} \cite{yang2025widerange4d}: Synthetic 4D scenes with different weather conditions, various objects, large motions, captured across 60 views at a resolution of 2560$\times$1440.
    \item \textit{Google Immersive} \cite{broxton2020immersive}: Seven indoor and outdoor scenes recorded with 46 cameras at a resolution of 2560$\times$1920, for immersive experiences.
    \item \textit{Technicolor}\cite{attal2023hyperreel}: Five indoor dynamic scenes recorded with 16 cameras arranged in a $4\times4$ array at a resolution of 2048$\times$1088.
    \item \textit{VRU} \cite{wu2025swift4d}: A high-dynamic basketball court scene with 34 views from AVS-VRU at a resolution of 1920$\times$1080 and 30 FPS, showcasing large-scale motion.
\end{itemize}

For training, we use 10 memory-friendly scenes from \textit{WideRange4D} covering diverse content and motion, and fine-tune on the ``trimming'' scene of \textit{MeetRoom}, leaving the other three \textit{MeetRoom} scenes for in-domain testing. Scene preparation mostly follows 3DGStream. Static 3DGS initialization consumes 40–60 min; the selected anchor is compressed (GPCC for positions, FCGS for attributes) with ~2 s total encode-decode latency and fed as frame-0 for tracking. Each following frame costs ~4 s for tracking and ~1 s for residual-Gaussian generation, requiring 20–30 min for 299 frames, which results in an overall per-scene preparation cost of 60–90 min. Except for anchor selection and one-time anchor coding, we preserve the native 3DGStream pipeline, and all precomputed Gaussian sequences are reused throughout compression evaluations.
Additional cross-scene tests are performed on diverse and high-dynamic datasets to validate the {robustness} of our methods.

\noindent{\textbf{Implementation Details.}} 
All experiments are conducted on NVIDIA RTX 4090 GPU. Key hyperparameters quantization step $q'$ = 1. When training, the GoF size is 10, whereas during inference, the sequence length is 300 for N3V\cite{li2022neural} and Meetroom\cite{li2022streaming}, and 100 for other datasets. We use the factorized prior as the entropy model for motions and the latent dimension of motion encoder and decoder is 128. To obtain different bitrates, $\lambda_{\text{size}} \in \{1e-3,  1e-1, 1\}$.  Each rate--distortion operating point uses a separately trained
  motion model, rather than a single continuously variable-rate
  model.

The motion encoder and decoder use MLPs with dimensions
  $4\!-\!64\!-\!64\!-\!64\!-\!128$ and
  $128\!-\!64\!-\!64\!-\!64\!-\!4$, respectively, with BatchNorm
  and LeakyReLU after each hidden layer.
  Together with the learned channel-wise factorized CDF model,
  the motion-coding core contains $40{,}068$ trainable parameters
  and occupies approximately $0.181$~MB as a compact checkpoint,
  including inference buffers but excluding the separate FCGS
  intra-frame model.
  Arithmetic coding uses 16-bit cumulative-frequency precision
  and a 32-bit coding interval.
  Position and attribute payloads are stored in separate,
  frame-indexed files, and the reported compressed size includes
  the transmitted payloads and their headers but excludes shared
  compression model weights.
  During training, reconstructed attributes are fed back as
  references for subsequent predictions, with the starting
  reference resampled every 10 optimization steps.

\noindent{\textbf{Evaluation Metrics.}} 
We evaluate D-FCGS++ using three kinds of metrics: {(1) PSNR and SSIM \cite{wang2004image} for spatial reconstruction quality and \textbf{100tLP} \cite{chu2020learning} as a temporal perceptual metric where lower values indicate better temporal consistency,} (2) Compressed size (MB/frame) for rate efficiency, and (3) rendering speed (FPS) plus encoding/decoding time (sec) for computational performance.

\begin{table}[t]
    \footnotesize
    \centering
    \caption{  Per-Scene quantitative comparison between 3DGStream and our D-FCGS++ across various scenes of different datasets. $\star$ denotes results reproduced by our implementation with the same input. The PSNR is measured in dB and the sizes are measured in MB. We use D-FCGS++-H here.}
    \label{tab:scene_comparison}
    \resizebox{\textwidth}{!}{
    \begin{tabular}{ll | lllll | lllll}
        \toprule
        \multirow{2}{*}{\textbf{Dataset}} & \multirow{2}{*}{\textbf{Scene}} & \multicolumn{5}{c|}{\textbf{3DGStream}*\cite{sun20243dgstream}} & \multicolumn{5}{c}{\textbf{D-FCGS++}} \\
        \cmidrule(lr){3-7} \cmidrule(lr){8-12}
        &  & \textbf{PSNR}  $\uparrow$ 
        & \textbf{SSIM} $\uparrow$ 
        &\textbf{LPIPS} $\downarrow$
        &\textbf{100tLP} $\downarrow$ 
        & \textbf{Size} $\downarrow$  
        & \textbf{PSNR} $\uparrow$ 
        & \textbf{SSIM} $\uparrow$ 
        &\textbf{LPIPS} $\downarrow$ 
        & \textbf{100tLP} $\downarrow$ 
        & \textbf{Size} $\downarrow$ 
        \\
        \midrule
        \textbf{N3V}\cite{li2022neural} & sear\_steak  & 34.39 & 0.961 & 0.106 & 0.9279 & 7.928 & 34.26 & 0.968 & 0.110 & 0.9752 & 0.483\\
        & flame\_steak &  34.81& 0.970& 0.106& 1.0413& 7.908& 34.58 & 0.968 & 0.107 & 1.0634 & 0.483\\
        & coffee\_martini& 28.77& 0.925& 0.142& 1.3849 & 8.181& 28.78 & 0.926 & 0.147 & 1.4186 & 0.818\\
        & cook\_spinach& 33.64& 0.966& 0.118& 0.9573& 7.983& 33.47 & 0.961 & 0.123 & 0.9888 & 0.542\\
        & flame\_salmon& 29.21& 0.934& 0.127& 1.4734 &8.082& 29.21 & 0.934 & 0.131 & 1.4768 & 0.755\\
        &  cut\_roasted\_beef& 34.49& 0.967& 0.117& 0.9055 & 7.947& 34.42& 0.964 & 0.119 & 0.9168 &0.531\\
        &{\textbf{Average}} & 32.55 & 0.954 & 0.119 & 1.1151 & 8.005 & 32.45  {\color{red} \footnotesize (-0.10)}  & 0.954 & 0.123 & 1.1399 & 0.602 {\color{blue} \footnotesize ($13\times$)}  \\
        
        \midrule
        \textbf{Immersive} \cite{broxton2020immersive}
        & welder   & 21.08& 0.777& 0.355& 1.4485 & 11.192& 21.06 & 0.764 & 0.353 & 1.4565 & 1.942\\
        & paint1  & 27.46& 0.912& 0.264& 0.3548 & 9.576& 27.42& 0.912 & 0.270 & 0.3912 & 1.243\\
        & paint2 & 25.27& 0.882& 0.278 & 0.3265 & 10.183& 25.28& 0.880 & 0.283 & 0.3709 & 1.423\\
        & truck & 23.16& 0.843 & 0.276 & 0.2492 & 10.045& 23.11& 0.842 & 0.282 & 0.2504 &1.339\\
        &  cave & 26.49& 0.843 & 0.326 & 1.6092 & 10.707& 26.45& 0.846 & 0.317 & 1.7163 &1.906\\
        &{\textbf{Average}} & 24.69 & 0.851 & 0.300 & 0.7976 & 10.341 & 24.66 {\color{red} \footnotesize (-0.03)} & 0.849 & 0.301 & 0.8371 & 1.571  {\color{blue} \footnotesize ($7\times$)}\\
        
        \midrule
        \textbf{Meetroom}\cite{li2022streaming}&  discussion  & 27.35& 0.955& 0.108& 0.3568 & 7.822& 27.27& 0.944& 0.116& 0.3444 & 0.318\\
        &  stepin  & 30.26& 0.950& 0.118& 0.4099 & 7.819&30.15& 0.940 & 0.145 & 0.4067 &0.288\\
        &  vrheadset  
        & 32.36 
        & 0.964 
        & 0.114 
        & 0.4310 
        & 7.774  
        & 32.33  
        & 0.963
        & 0.115  
        & 0.4316 
        & 0.255
        \\
        &{\textbf{Average}} & 29.99 & 0.956 & 0.113 & 0.3992 & 7.805 & 29.92 {\color{red} \footnotesize (-0.07)} & 0.949 & 0.125 & 0.3942 & 0.287 {\color{blue} \footnotesize ($27\times$)} \\
        
        \midrule
        \textbf{Technicolor}\cite{sabater2017dataset}&  fabien& 29.88& 0.918 & 0.181 & 0.2674 & 8.196& 29.82& 0.910 & 0.198 & 0.2332 &0.541\\
        & painter  & 28.80& 0.925 & 0.105 & 1.1138 & 8.307&28.75& 0.917 & 0.129 & 1.1290 & 0.634\\
        & theater  & 27.87& 0.889 & 0.116 & 0.2535 & 8.668& 27.82& 0.886 & 0.122 & 0.2493 &0.987\\
        &{\textbf{Average}} & 28.85 & 0.911 & 0.134 & 0.5449 & 8.390 & 28.80 {\color{red} \footnotesize (-0.05)}& 0.904 & 0.150 & 0.5372 & 0.721 {\color{blue} \footnotesize ($12\times$)} \\
        
        \midrule
        \textbf{VRU}\cite{wu2025swift4d} 
        & basketball  
        & 24.86
        & 0.898
        & 0.204
        & 0.1529 
        & 8.945
        & 24.82 
        & 0.866 
        & 0.226 
        & 0.1757 
        & 1.319
        \\
        &{\textbf{Average}} 
        & 24.86 
        & 0.898 
        & 0.204 
        & 0.1529 
        & 8.945 
        & 24.82 {\color{red} \footnotesize (-0.04)}
        & 0.866 
        & 0.226 
        & 0.1757 
        & 1.319 {\color{blue} \footnotesize ($7\times$)} \\

        \midrule
        \multicolumn{2}{c|}{\textbf{Overall Average}} 
        & \textbf{28.90} 
        & \textbf{0.916} 
        & \textbf{0.176} 
        & \textbf{0.7591}
        & \textbf{8.737} 
        & \textbf{28.83} {\color{red} \footnotesize (-0.07)} & \textbf{0.911 }
        & \textbf{0.183} 
        & \textbf{0.7775} 
        & \textbf{0.878} {\color{blue} \footnotesize ($10\times$)} \\
        \bottomrule
    \end{tabular}
        }
\end{table}

\begin{figure}[h]
    \centering
    \includegraphics[width=1\linewidth]{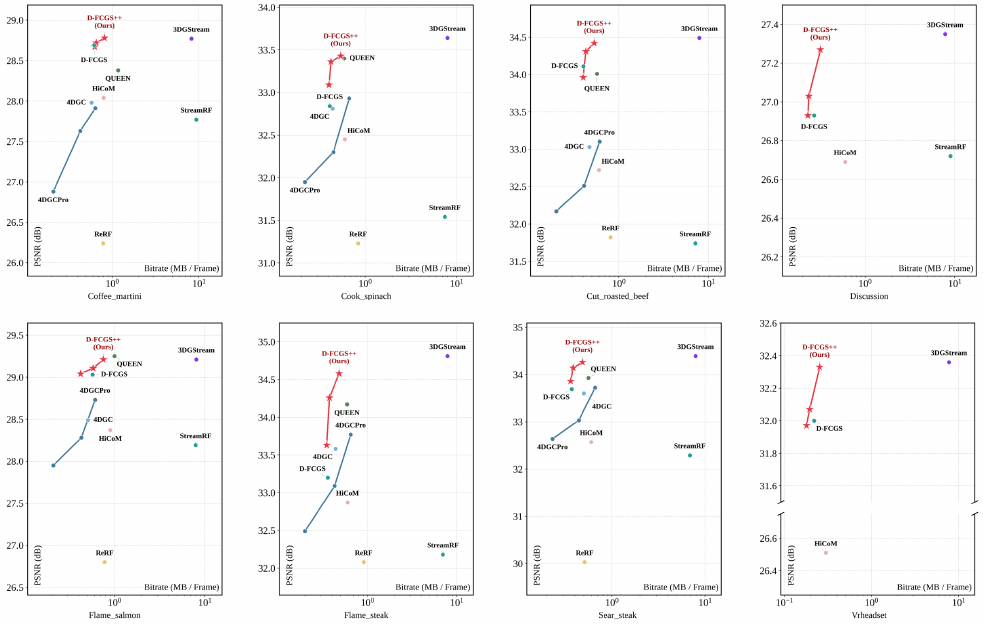}
    \caption{  Per-scene Rate–distortion curves (GoF=10) on the 6 N3V and 2 Meetroom scenes on available methods.}
    \label{fig:perscene-RD}
\end{figure}

\begin{table}[t]
  \centering
  \footnotesize
  \caption{  The BD-PSNR results of our D-FCGS++, TeTriRF, 4DGC and 4DGCPro when compared with ReRF on N3V datasets. All comparisons use the common rate interval of $0.45$--$0.60$~MB/frame.
  }
  \label{tab:response_bd_psnr}
  \begin{tabular}{l lllll}
      \hline
      Method 
      &  ReRF \cite{wang2023neural}
      & TeTriRF \cite{wu2024tetrirf}
      & 4DGC~\cite{hu20254dgcrateaware4dgaussian}
      & 4DGCPro ~\cite{zheng20254dgcpro}
      & D-FCGS++ \\
      \hline
      BD-PSNR (dB) $\uparrow$ 
       & 0.0 
      & $+0.892$ 
      & $+1.875$ 
      & $+1.626$  
      & $+2.617$ \\
      \hline
  \end{tabular}
\end{table}

\begin{figure}[t!]
    \centering
    \includegraphics[width=1\linewidth]{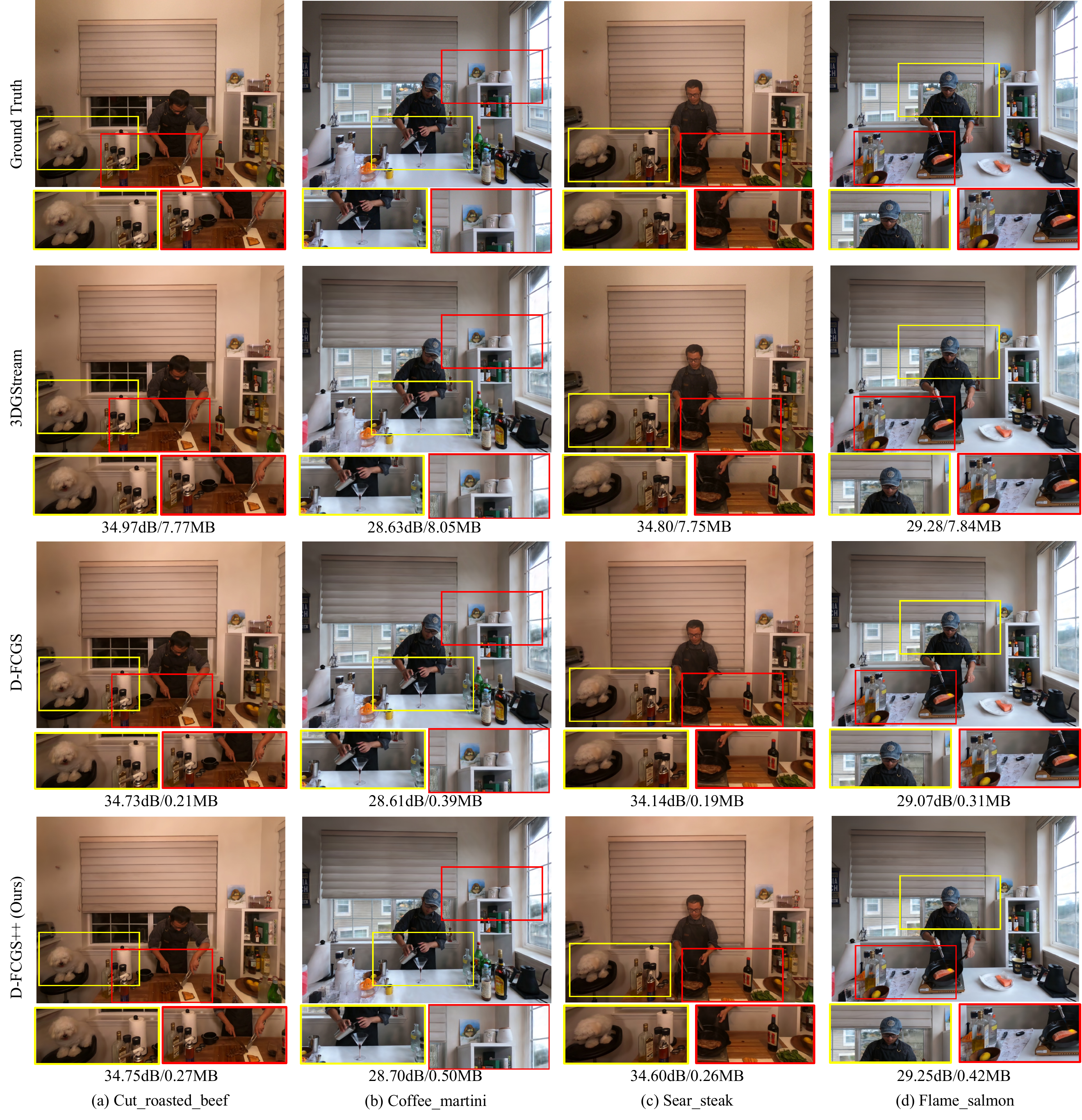}
    \caption{\textbf{Qualitative comparison of rendering results on N3V dataset.} Visual comparisons between (1) Ground Truth, (2) 3DGStream, and (3) our D-FCGS++. D-FCGS++ significantly reduces storage size while maintaining comparable high fidelity to 3DGStream.}
    \label{fig:N3Vcompare}
\end{figure}

\begin{figure}[t!]
    \centering
    \includegraphics[width=1\linewidth]{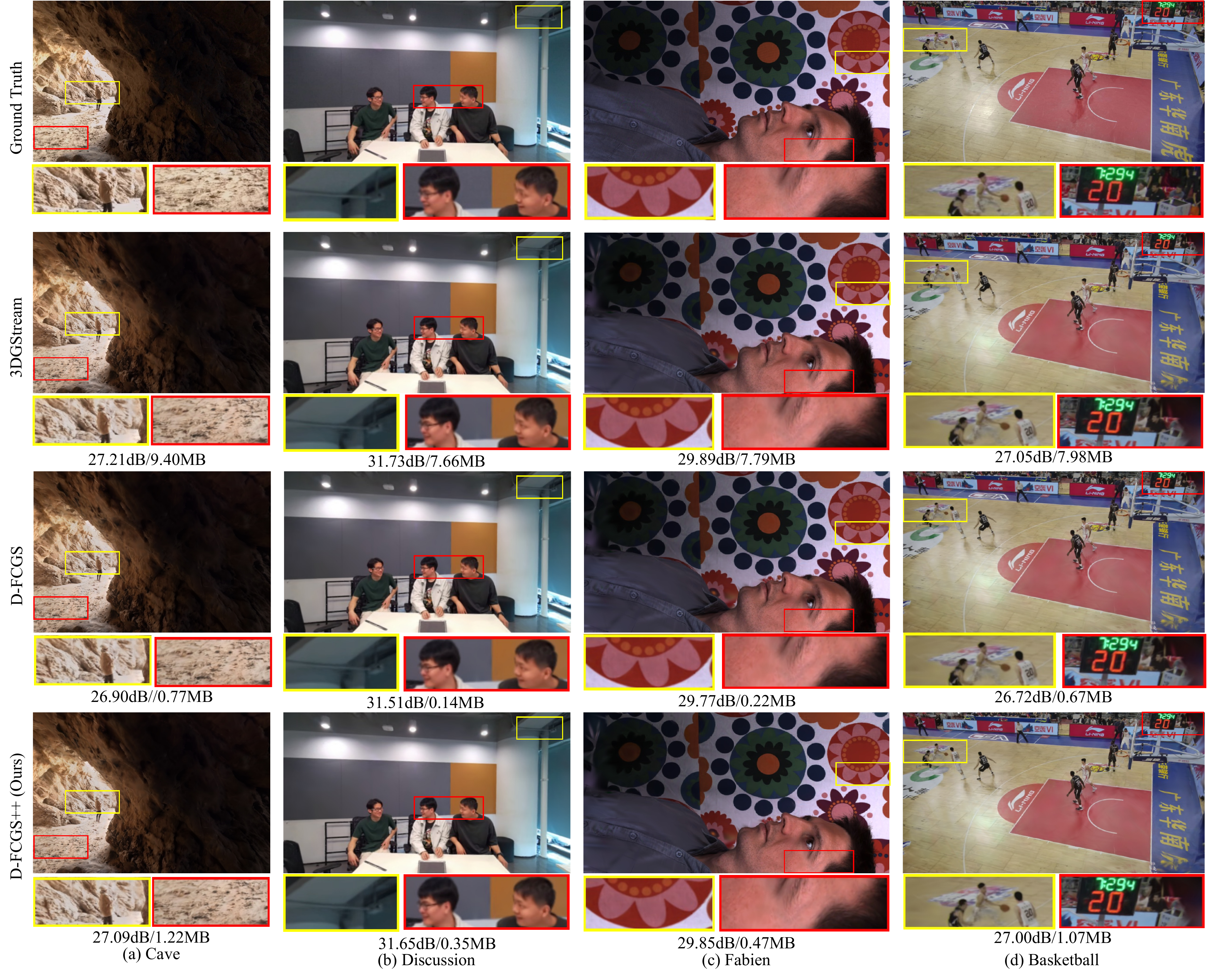}
    \caption{\textbf{Qualitative comparison of rendering results on other dataset.} (Cave for Immersive\cite{broxton2020immersive},Discussion for Meetroom\cite{li2022streaming}, Fabien for Technicolor\cite{attal2023hyperreel} and Basketball for VRU\cite{wu2025swift4d}. Visual comparisons between (1) Ground Truth, (2) 3DGStream, and (3) our D-FCGS++. D-FCGS++ significantly reduces storage size while maintaining comparable high fidelity to 3DGStream. }
    \label{fig:othercompare}
\end{figure}

\begin{figure}[t!]
    \centering
    \includegraphics[width=1\linewidth]{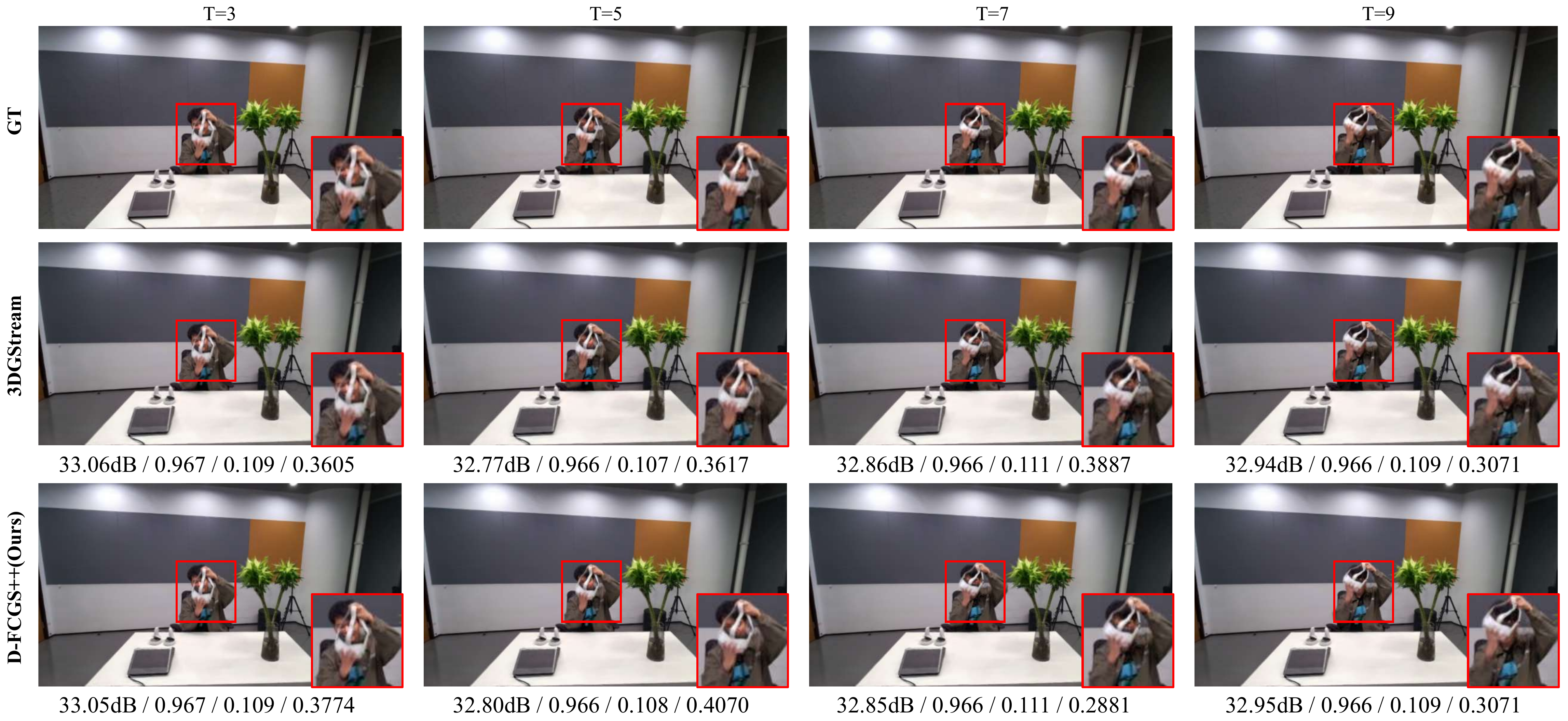}
    \caption{{ \textbf{Qualitative comparison of consecutive frames.} We visualize the Meetroom-vrheadset scene between ground truth, 3DGStream and our D-FCGS++ for the 3-rd, 5-th, 7-th, 9-th frame in one GoF (GoF=10). PSNR, SSIM, LPIPS and 100tLP are listed below. D-FCGS++ maintains the acceptable spatial and temporal visual quality to 3DGStream, with significant storage size reduction. }}
    \label{fig:temporal-frames}
\end{figure}

\begin{table}[t]
    \footnotesize
    \centering
    \caption{Quantitative complexity analysis per frame on N3V~\cite{li2022neural}  dataset. \textit{Total} represents the sum of encoding, decoding and rendering time. For our method, the result is calculated based on a GoF size of 10. }
    \label{tab:complexity}
    \begin{tabular}{l | llllll}
    \toprule
    \textbf{Method}  
    & \textbf{Encode (s)} 
    & \textbf{Decode (s)} 
    & \textbf{Render (ms)} 
    & \textbf{Total Time (s)} 
    & {\textbf{Throughput (FPS)}} \\
    \midrule
    D-FCGS \cite{zhang2025d}  & 1.97  & 2.13 & 4.7 & 4.10  &0.24  \\
    \textbf{D-FCGS++}   & \textbf{1.38} & \textbf{0.33} & \textbf{4.7} & \textbf{1.71} &\textbf{0.58} {\color{blue} \footnotesize{($2.4\times$)}} \\
    \qquad $I_0$-frame  & 2.20 & 1.41 & 4.7 & 3.61  &0.28\\
    \qquad $I_{key}$-frame  & 1.20 & 0.85 & 4.7 & 2.05  &0.49\\
    \qquad $P$-frame   & 1.40 & 0.27 & 4.7 & 1.67  &0.60 \\
    \bottomrule
    \end{tabular}
\end{table}

\subsection{Benchmark Comparison}
\label{sec:Q1}

\noindent{\textbf{Benchmark Methods.}} As the first feedforward inter-frame codec for Gaussian point clouds, D-FCGS++ faces unique evaluation challenges due to the absence of directly comparable optimization-free approaches. Our analysis therefore encompasses two categories of benchmark methods in optimization-based dynamic scene reconstruction: (1) \textit{NeRF-based} techniques including K-Planes \cite{fridovich2023k}, HyperReel \cite{attal2023hyperreel}, NeRFPlayer \cite{song2023nerfplayer}, StreamRF \cite{li2022streaming}, ReRF \cite{wang2023neural}, and TeTriRF \cite{wu2024tetrirf}; and (2) \textit{Per-Frame Gaussian} methods including D-3DG \cite{luiten2024dynamic}, HiCoM \cite{gao2024hicom}, 3DGStream \cite{sun20243dgstream}, QUEEN \cite{girish2024queen}, 4DGC \cite{hu20254dgcrateaware4dgaussian}, 4DGCPro~\cite{zheng20254dgcpro} and D-FCGS~\cite{zhang2025d}. 
{ We also add two types of compression baselines with exactly same input, by taking per-frame Gaussian sequences produced by 3DGStream as input to isolate compression performance from reconstruction quality: (1) Intra-frame compression method: \textit{Frame-wise FCGS} and \textit{Frame-wise GPCC}, compressing each frame independently without temporal prediction; (2) Generic inter-frame residual baseline: \textit{Inter-frame ZSTD}, which losslessly compresses position and attribute residuals via ZSTD without learned neural autoencoders.}
While this comparison inherently favors optimization-based approaches  that benefit from scene-specific tuning, it provides critical insights into D-FCGS++'s performance relative to current paradigms in dynamic scene compression.

\noindent{\textbf{Quantitative Results.}} 
D-FCGS++ exhibits a superior rate-distortion trade-off on diverse datasets. Specifically, it systematically delivers either the most compact bitstream at equivalent PSNR levels, or superior rendering fidelity under strict storage constraints. As shown in Table \ref{tab:n3v_result}, on the N3V dataset, D-FCGS++ achieves superior performance at different quality levels. Specifically, with comparable size (around 0.45MB), D-FCGS++ achieves the best PSNR (32.05dB) and SSIM (0.952) compared to 4DGCPro~\cite{zheng20254dgcpro}. 
Taking identical GS sequences as input, frame-wise FCGS achieves a \textbf{3.5$\times$} compression ratio compared with 3DGStream~\cite{sun20243dgstream}, at the cost of a 0.55 dB PSNR drop. By contrast, GPCC yields inferior compression efficiency relative to 3DGStream's original Neural Transformation Cache (NTC) storage scheme. Furthermore, inter-frame ZSTD delivers a \textbf{1.3$\times$} compression gain over 3DGStream; as it is a lossless compression method, the rendering quality remains unchanged. Meanwhile, our D-FCGS++ achieves remarkable average size of \textbf{0.46MB, 0.48MB, 0.60MB} per frame, representing a \textbf{17.4$\times$, 16.7$\times$, 13.4$\times$} size reduction compared to 3DGStream~\cite{sun20243dgstream}, respectively, while incurring only marginal PSNR degradation.

Table~\ref{tab:meetroom_result} demonstrates the quantitative results on the \textit{stepin} scene from MeetRoom dataset. D-FCGS++ achieves a remarkable \textbf{27$\times$} size reduction (from 7.81MB to 0.288MB) compared to 3DGStream~\cite{sun20243dgstream} , while the PSNR drops only by \textbf{0.11dB} (from 30.26dB to 30.15dB).

Per-scene results across diverse datasets are listed in Table \ref{tab:scene_comparison}. {The corresponding per-scene RD curves are illustrated in Fig.~\ref{fig:perscene-RD}.} 
Across 18 scenes from five datasets, PSNR/SSIM/LPIPS drop from $28.90/0.916/0.176$ to $28.83/0.911/0.183$, while storage decreases from $8.737$ MB to $0.878$ MB. The temporal-consistency metric $100\times\mathrm{tLP}$ changes from $0.7591$ to $0.7775$, with only a marginal increase of $0.0184$. This indicates that our D-FCGS++ introduces negligible degradation in both spatial and temporal fidelity, while achieving about $10\times$ size reduction compared to 3DGStream, with per-dataset compression ratios ranging from $7\times$ to $27\times$. 
We additionally compute BD-PSNR relative to ReRF, together with TeTriRF, 4DGC, and 4DGCPro using the N3V dataset-averaged R-D points in Fig.~\ref{fig:teaser}.
For these comparisons, the common interval is $0.45$--$0.60$~MB/frame. As shown in Table~\ref{tab:response_bd_psnr}, D-FCGS++ achieves 2.617dB BD-PSNR gain against ReRF and outperforms all the other reference methods.

\noindent{\textbf{Qualitative Results.}} 
We present qualitative comparisons with 3DGStream\cite{sun20243dgstream} in Fig.~\ref{fig:N3Vcompare} and Fig.~\ref{fig:othercompare}. The evaluation spans the N3V dataset (e.g., \textit{Cut\_roasted\_beef} and \textit{Coffee\_martini}) alongside a diverse set of scenes from other benchmarks, including \textit{Cave} ({Immersive}), \textit{Discussion} ({MeetRoom}), \textit{Fabien} ({Technicolor}), and \textit{Basketball} ({VRU}). As highlighted by the zoomed-in yellow and red insets, our D-FCGS++ remarkably preserves fine-grained scene details, such as complex reflections on glass bottles, intricate facial features, and the sharp boundaries of moving subjects, achieving a visual fidelity virtually indistinguishable from the baseline 3DGStream. More importantly, as indicated by the quantitative metrics beneath each rendered image, D-FCGS++ delivers this comparable high-fidelity rendering while reducing the storage payload by an order of magnitude. For instance, for the \textit{Cut\_roasted\_beef} scene, our method compresses data per-frame from \textbf{7.77MB} to \textbf{0.27MB}, while the PSNR drops  by only \textbf{0.22dB} (from 34.97dB to 34.75dB). This validates that our decoupled motion compression strategy effectively eliminates spatio-temporal redundancy without compromising visual quality.

\noindent{\textbf{Complexity Analysis.}} 
The complexity analysis is presented in Table~\ref{tab:complexity}. 
Crucially, our compression strategy is decoupled from the underlying scene reconstruction. This eliminates the extensive optimization phases, often requiring tens of seconds to several minutes, inherent in competing workflows. Therefore, we omit comparisons with optimization-based compression methods in Table~\ref{tab:complexity}. 
On N3V dataset, our D-FCGS++ requires 1.38 s/frame for encoding and 0.33 s/frame for decoding, corresponding to 0.72 FPS and 3.03 FPS, respectively. Its rendering time is 4.7 ms/frame, corresponding to approximately 213 FPS. Including encoding, decoding, and rendering, the sequential end-to-end latency is approximately 1.71 s/frame, which translates to a streaming throughput of 0.58 FPS. Compared with D-FCGS, D-FCGS++ improves the streaming throughput from 0.24 FPS to 0.58 FPS by $2.4\times$. Our pipeline has not been hardware optimized and operates comfortably within a second-level runtime during both encoding and decoding, paving the way toward future streamable feed-forward compression.

\begin{table}[tb]
    \footnotesize
    \centering
    \caption{  Ablation studies between D-FCGS and D-FCGS++ on N3V dataset. }
    \label{tab:abl}
    \begin{tabular}{l | l l}
    \toprule
    \textbf{Method}  & \textbf{PSNR (dB)} & \textbf{Size (MB)}  \\
    \midrule
    D-FCGS \cite{zhang2025d}  ($\lambda = 1e-3$) & 31.91 & 0.46 \\
    
    \textbf{D-FCGS++-H ($\lambda = 1e-3$)} & \textbf{32.45} & \textbf{0.60} \\
    \qquad w/o $I_0$-frame Compression 
    & 32.49 {\color{blue}(+0.04 dB)}  
    &0.74 {\color{blue}(+0.14 MB)} \\
    \qquad w/o $I_{key}$-frame Design 
    & 32.37 {\color{blue}(-0.08 dB)}& 0.29 {\color{blue}(-0.31 MB)}  \\
    
    \qquad w/o Position-Attribute Decoupling
    & 29.28 {\color{blue}(-3.17 dB)} 
    & 0.40  {\color{blue}(-0.20 MB)}  \\
    
    \qquad w/o Residual Branch 
    &32.26 {\color{blue}(-0.19 dB)}   
    & 0.59 {\color{blue}(-0.01 MB)}\\

    \qquad w/o New Motion Codec (factorized prior) 
    & 32.03 {\color{blue}(-0.42 dB)}  
    & 0.67 {\color{blue}(+0.07 MB)} \\
    \bottomrule
    \end{tabular}
\end{table}

\begin{figure}[t]
    \centering
    \includegraphics[width=1\linewidth]{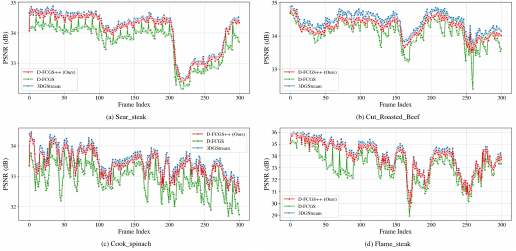}
    \caption{Quality fluctuations on four scenes of N3V dataset.}
    \label{fig:trend}
\end{figure}

\begin{figure}[t]
    \centering
    \includegraphics[width=1\linewidth]{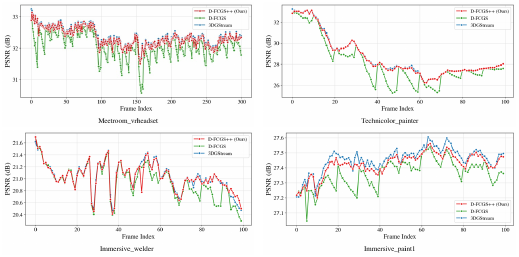}
    \vspace{-0.6cm}
    \caption{Quality fluctuations on more diverse datasets, including MeetRoom, Technicolor and Google Immersive}.
    \label{fig:trend2}
\end{figure}

\begin{figure}[t]
    \centering
    \includegraphics[width=1\linewidth]{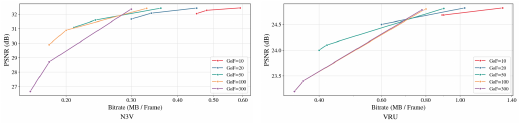}
    \caption{{ Rate-distortion curves under different GoF lengths on N3V and VRU dataset.}}
    \label{fig:gof-rd}
\end{figure}

\begin{table}[tb]
\footnotesize
    \centering
    \caption{  Ablation on prior type and latent dimension of motion encoder and decoder.}
    \begin{tabular}{ll | ll llll}
        \toprule
         \textbf{Prior Type}   & \textbf{Dim}  & \textbf{PSNR(dB)} & \textbf{Size(MB)} &  \textbf{Param.}  &\textbf{FLOPs} &\textbf{Encode(s)} &\textbf{Decode(s)} \\
         \midrule
        Hyper Prior  & 128  & 32.03 & 0.67& 7.819M & 62.57G &  1.66 & 1.39\\
        Factorized Prior & 32 & 32.05 & 0.63& 23.56K & 4.20G &1.37 & 0.38\\
        Factorized Prior & 64 & 32.05 & 0.61& 29.06K & 5.02G &  1.33 & 0.30\\
        \textbf{Factorized Prior (Ours)} 
        &\textbf{128} 
        &\textbf{32.06} 
        &\textbf{0.59} 
        &\textbf{40.07K} 
        &\textbf{ 6.66G} 
        &\textbf{ 1.38} 
        &\textbf{ 0.33} 
        \\
         \bottomrule
    \end{tabular}
    \label{tab:prior}
\end{table}

\begin{table}[tb]
    \footnotesize
    \centering
    \caption{Ablation of Effect of Residual branch on N3V \cite{li2022neural} dataset.}
    \label{tab:abltion-of-add}
    \begin{tabular}{l | ll | ll }
        \toprule
        \multirow{2}{*}{\textbf{Scene}} & \multicolumn{2}{c|}{\textbf{w/o Residual}} & \multicolumn{2}{c}{\textbf{w/ Residual}} \\
        \cmidrule(lr){2-3} \cmidrule(lr){4-5}
        & \textbf{PSNR (dB)} $\uparrow$ & \textbf{Size(MB)} $\downarrow$ & \textbf{PSNR} $\uparrow$ & \textbf{Size(MB)} $\downarrow$ \\
        \midrule
        sear\_steak  & 34.06 & 0.483 & 34.26& 0.483
\\
        flame\_steak & 33.88 & 0.478 & 34.58& 0.483
\\
        coffee\_martini      & 28.77 & 0.811 & 28.78& 0.818
\\
        cook\_spinach      & 33.39 & 0.536 & 33.47& 0.542
\\
        flame\_salmon       & 29.20 & 0.750 & 29.21& 0.755
\\
        cut\_roasted\_beef         & 34.26 & 0.526 & 34.42  & 0.531
\\
        \midrule
        \textbf{Average} & \textbf{32.26} & \textbf{0.597} & \textbf{32.45} {\color{blue} \footnotesize{(+0.19)}}  & \textbf{0.602} {\color{blue} \footnotesize{(+0.005)}} \\
        \bottomrule
    \end{tabular}
\end{table}

\begin{figure}[t]
    \centering
    \includegraphics[width=1\linewidth]{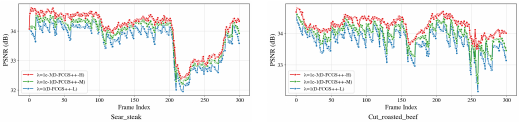}
    \caption{  Frame-wise PSNR of D-FCGS++ at three rate–distortion operating points on two scenes of N3V}
    \label{fig:lamda-psnr}
\end{figure}

\begin{figure}[t!]
    \centering
    \includegraphics[width=1\linewidth]{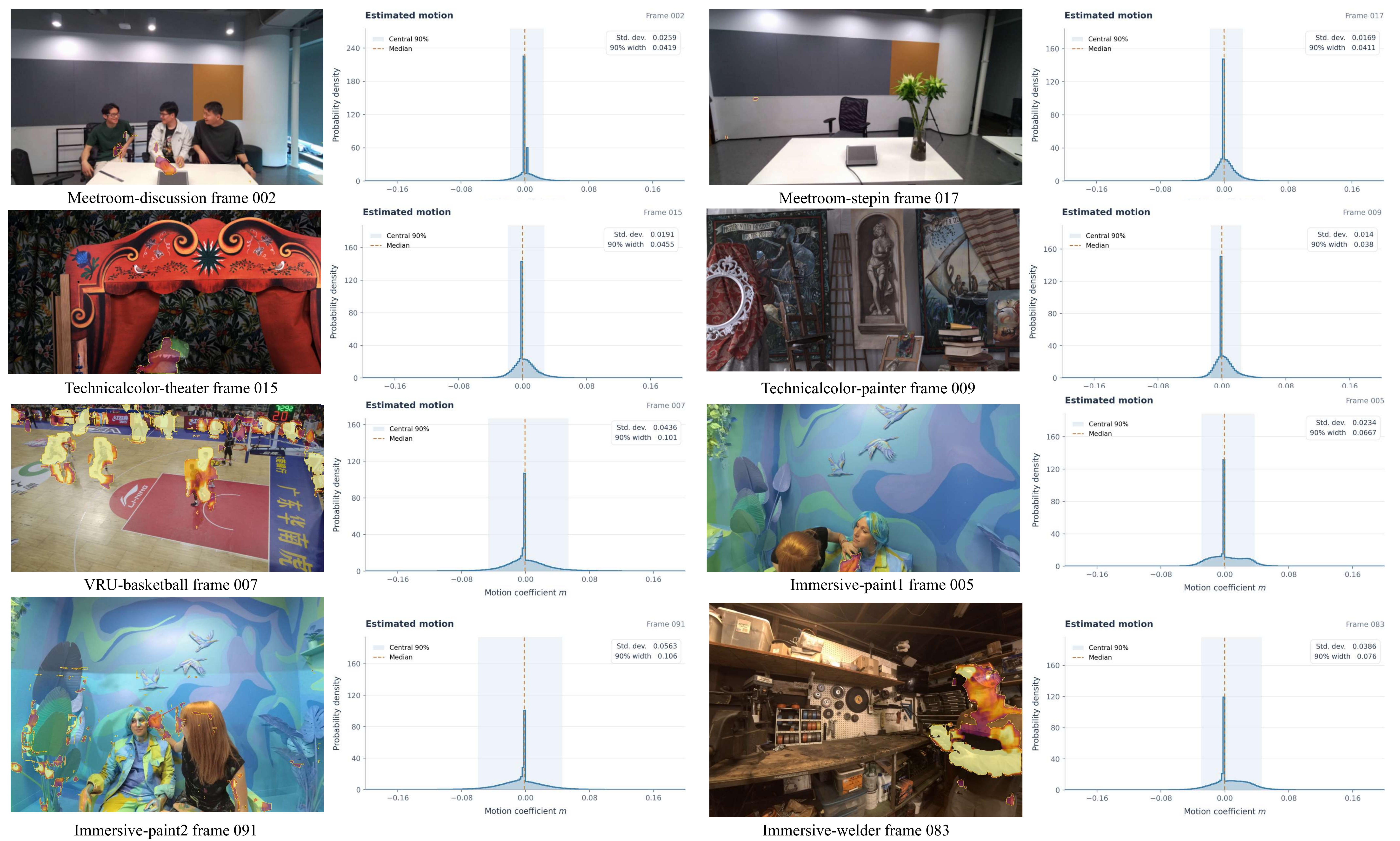}
    \caption{ \textbf{Analysis of scene motion complexity}. Left figures show the motion heatmap, highlighting the motion areas. Right figures show the motion feature histograms of current frames.}
    \label{fig:motion-feature-histograms}
\end{figure}

\begin{table}[tb]
    \centering
    \footnotesize
    \caption{Storage breakdown of 3DGStream, D-FCGS, D-FCGS++ averaged on N3V dataset. Note that Residual$\star$ size has already been incorporated into the each frame, and the total size is calculated by $\frac{I_0 + I_{key} * N_{key} + P * N_{P}}{N}$, where $N=1+N_{key}+N_{P}$. Taking $N$ as 300 frames for an example, $N_{key}$ is 29 and $N_{P}$ is 270. }
    \begin{tabular}{l|lllll}
        \toprule
        \textbf{Method} & \textbf{$I_0$ (MB)} & \textbf{$I_{key}$ (MB)} & \textbf{$P$-frame (MB)}  & \textbf{Residual$\star$ (MB) } & \textbf{Total (MB) } \\ 
        \midrule
        3DGStream~\cite{sun20243dgstream} & 45.290    &7.880 & 7.880  & 0.280 & 8.01 \\
        D-FCGS~\cite{zhang2025d}     & 45.290  & 0.310 &  0.310   {\color{blue} \footnotesize ($25\times$)} & - &   0.46  {\color{blue} \footnotesize ($17\times$)}    \\ 
        \textbf{D-FCGS++-L}  &2.10 &3.426 & 0.133  {\color{blue} \footnotesize ($61\times$)} &  0.005& 0.46 {\color{blue} \footnotesize{(17$\times$)}}
        \\
        \bottomrule
    \end{tabular}
    \label{tab:storage-breakdown}
\end{table}

\subsection{Ablation Study}
\label{sec:Q3}

In this section, we evaluate key components of D-FCGS++ through systematic ablation studies. We further present the quality fluctuation during inter-frame encoding and decoding process, and detailed storage breakdown.

\noindent{\textbf{Ablation study on Each Module.}}
To evaluate individual performance gains, we conduct a one-factor-at-a-time ablation by disabling anchor-frame compression, key-frame design, position-attribute decoupling, the residual branch, and our motion codec. Results are listed in Table~\ref{tab:abl}.
Relative to the full model (32.45 dB, 0.60 MB/frame), $I_0$-frame compression reduces the storage by 0.14 MB/frame (18.9\%) with only a 0.04 dB PSNR trade-off. Removing the $I_{\mathrm{key}}$-frame design, position--attribute decoupling, and residual branch decreases PSNR by 0.08 dB, 3.17 dB, and 0.19 dB, respectively, while reducing storage size by 0.31 MB/frame, 0.20 MB/frame and 0.01 MB/frame. Moreover, replacing the proposed motion codec with a factorized prior decreases PSNR by 0.42 dB while increasing the size by 0.07 MB/frame.

\noindent{\textbf{Hyperprior vs Factorized Prior.}}
To compare the entropy model, we analyze the impact of different prior types and latent dimensions on rate-distortion (R-D) performance together with the model complexity. The factorized prior models latent channels independently
using learned marginal distributions, whereas the hyperprior
predicts adaptive latent distributions from auxiliary hyperlatents
and spatial and attribute context in our baseline. This adaptive
modeling introduces additional networks and an extra entropy-coded
stream, increasing both model complexity and encoding/decoding
cost. We compare them in Table~\ref{tab:prior}. At a latent dimension of 128, the factorized-prior codec requires 40.07K parameters and 6.66G affine FLOPs, compared with 7.819M parameters and 62.57G affine FLOPs for the hyperprior baseline. Together with the rate--distortion results, these
findings support our choice of the 128-dimensional factorized
prior as a favorable trade-off between compression performance
and complexity.

\noindent{\textbf{Per-Scene Results with the Residual Path.}} As listed in Table \ref{tab:abltion-of-add}, we compare the performance with and without the residual path. The results demonstrate that integrating this branch yields an average PSNR improvement of 0.19 dB across the N3V dataset, while incurring a strictly negligible storage overhead of merely 0.005 MB per frame. This verifies its crucial role in recovering emerging complex motions and preserving high rendering fidelity.

\noindent{\textbf{Effect of GoF Length.}}
We adopt a GoF size of 10 matching our training configuration. We further evaluate GoF lengths of 10, 20, 50, 100 and 300, with corresponding R-D curves for N3V and VRU shown in Fig.~\ref{fig:gof-rd}. The default GoF=10 in the original manuscript is a conservative rather than universally optimal setting: frequent key-frame refreshes preserve reconstruction quality yet incur extra storage overhead. On N3V, GoF=50/100 yields better rate-distortion trade-offs at certain bit-rate ranges, while GoF=20/50 strikes a good balance for VRU. Longer GoFs cut key-frame overhead, whereas shorter GoFs suppress temporal distortion via more frequent reference updates. Even with a suboptimal GoF of 10, D-FCGS++ still achieves R-D performance competitive with state-of-the-art baselines on N3V. We note the limitation of fixed GoF and leave content-adaptive GoF for future work.

\noindent{\textbf{Analysis of Quality Fluctuations.}} { As depicted in Fig.~\ref{fig:trend} and Fig.~\ref{fig:trend2}, D-FCGS++ maintains remarkably stable and marginal decompression quality gaps to the original 3DGStream-generated Gaussians throughout the entire sequence on diverse datasets, including N3V, MeetRoom, Technicolor and Immersive. Furthermore, D-FCGS++ outperforms D-FCGS by eliminating the error propagation. This demonstrates our method's effectiveness in preserving visual fidelity across extended temporal segments.}

\noindent\textbf{Analysis of Quantization Error.} We fix the quantization step size to 1 during training and instead control
quantization-error-related rate--distortion trade-offs via the weighting
hyper-parameter $\lambda_{\text{size}}$ in our composite loss
$\mathcal{L} = \mathcal{L}_{\text{render}} + \lambda_{\text{size}} \mathcal{L}_{\text{rate}} + \mathcal{L}_{\text{motion}}$.
This hyper-parameter implicitly governs the effective quantization error,
bitrate, and rendering fidelity. Fig.~\ref{fig:lamda-psnr} presents frame-wise
quality-fluctuation curves under three $\lambda_{\text{size}}$ settings across
long GoF groups. A small $\lambda_{\text{size}}$ keeps quantization errors low,
yielding higher bitrates and better rendering quality with only mild intra-GoF
degradation. In contrast, a larger $\lambda_{\text{size}}$ enforces stronger
bitrate compression at the cost of larger effective quantization error, causing
more pronounced quality drops within each GoF.

\noindent\textbf{Effect of Scene Motion Complexity.} 
Significant compression-performance discrepancies can be observed across datasets. From Table~\ref{tab:scene_comparison}, our method delivers around \(7\times\) compression for Immersive and VRU, and up to \(27\times\) inter-frame motion compression for MeetRoom. Such gaps originate from scene-dependent motion characteristics, visualized via feature-magnitude histograms in Fig.~\ref{fig:motion-feature-histograms}. Scenes dominated by static areas or slow motion, such as MeetRoom, exhibit feature motions clustered near zero and attain high compression ratios, whereas highly dynamic scenes (Immersive and VRU dataset) present large motion variance and are less compressible.

\noindent\textbf{Storage Breakdown of I-frame, Key-frame and P-frames.} As listed in Table~\ref{tab:storage-breakdown}, our D-FCGS++ drastically reduces the Anchor-frame ($I_0$) size from 45.29~MB to just 2.10~MB via the initial compression stage. More importantly, empowered by the highly efficient decoupled autoencoder, the predictively-coded $P$-frames are compressed to a mere 0.13~MB. 
{We observe that key-frames incur relatively high storage overhead. This arises because key-frames adopt FCGS for attribute compression, combined with lossless compression of positional motion residuals using ZSTD. This lossless mechanism ensures strict point-to-point correspondence of Gaussians across the entire sequence and prevents error propagation between adjacent frames. Nevertheless, it results in higher storage cost for key-frames compared with P-frames.}
While periodic \(I_{key}\) frames incur 3.426 MB overhead, this cost is effectively amortized across the GoF, yielding a highly compact average payload of only 0.46 MB.

\section{Conclusion}

In this paper, we present D-FCGS++, a feedforward compression framework for dynamic 3D Gaussian Splatting that eliminates the need for per-scene optimization and enables zero-shot, scalable streaming of free-viewpoint video. Unlike prior approaches that tightly couple reconstruction with compression, our method systematically organizes dynamic sequences into a Group-of-Frames (GoF) structure and introduces dedicated compression tools for anchor, key, and predictive frames. A key design principle is the explicit decoupling of geometry from appearance: spatial position residuals are losslessly encoded to preserve temporal point correspondence, while dense attribute residuals for $P$-frames are compressed via a highly efficient neural autoencoder. To further enhance visual fidelity under complex motion, we propose an independent residual branch that isolates and merges unaligned new Gaussians just prior to rendering, incurring negligible overhead. Extensive experiments across diverse datasets demonstrate that D-FCGS++ achieves a state-of-the-art rate-distortion trade-off. Notably, our method delivers a $17\times$ reduction in overall storage compared to existing method, without requiring any per-scene optimization, with isolated $P$-frame compression ratios exceeding $60\times$. It is worth clarifying that our zero-shot, optimization-free capability holds exclusively for the compression pipeline. Our codec requires temporally consistent per-frame dynamic Gaussian-Splatting sequences generated by upstream one-time per-scene reconstruction (e.g., 3DGStream). Targeting the transcoding scenario, our system compresses pre-reconstructed Gaussian content for large-scale streaming and substantial compression gains amortize the upfront reconstruction cost across end-user sessions. These results validate the feasibility and high efficiency of scene-agnostic feedforward compression for dynamic 3DGS applications. 

\Acknowledgements{This work was partly supported by National Natural Science Foundation of China (62431015, 62571317, 62501387), Science and Technology Commission of Shanghai Municipality (25511106700), Special Fund for Promoting High-Quality Industrial Development (2025358), Shanghai QiYuan Innovation Foundation, the Fundamental Research Funds for the Central Universities, Shanghai Key Laboratory of Digital Media Processing and Transmission under Grant 22DZ2229005, 111 project BP0719010.}

\footnotesize
\bibliographystyle{scis}
\bibliography{ref}

\begin{thebibliography}{10}
\providecommand{\url}[1]{\texttt{#1}}
\providecommand{\urlprefix}{URL }
\providecommand{\bibinfo}[2]{#2}

\bibitem{kerbl20233d}
Kerbl B, Kopanas G, Leimk{\"u}hler T,  et~al.
\newblock 3d gaussian splatting for real-time radiance field rendering.
\newblock ACM Trans. Graph., 2023, 42: 139--1

\bibitem{yang2024deformable}
Yang Z, Gao X, Zhou W,  et~al.
\newblock Deformable 3d gaussians for high-fidelity monocular dynamic scene
  reconstruction.
\newblock In: Proceedings of the IEEE/CVF conference on computer vision and
  pattern recognition, 2024.
\newblock 20331--20341

\bibitem{wu20244d}
Wu G, Yi T, Fang J,  et~al.
\newblock 4d gaussian splatting for real-time dynamic scene rendering.
\newblock In: Proceedings of the IEEE/CVF conference on computer vision and
  pattern recognition, 2024.
\newblock 20310--20320

\bibitem{li2024spacetime}
Li Z, Chen Z, Li Z,  et~al.
\newblock Spacetime gaussian feature splatting for real-time dynamic view
  synthesis.
\newblock In: Proceedings of the IEEE/CVF Conference on Computer Vision and
  Pattern Recognition, 2024.
\newblock 8508--8520

\bibitem{yang2023real}
Yang Z, Yang H, Pan Z,  et~al.
\newblock Real-time photorealistic dynamic scene representation and rendering
  with 4d gaussian splatting.
\newblock arXiv preprint arXiv:2310.10642, 2023

\bibitem{sun20243dgstream}
Sun J, Jiao H, Li G,  et~al.
\newblock 3dgstream: On-the-fly training of 3d gaussians for efficient
  streaming of photo-realistic free-viewpoint videos.
\newblock In: Proceedings of the IEEE/CVF Conference on Computer Vision and
  Pattern Recognition, 2024.
\newblock 20675--20685

\bibitem{hu20254dgcrateaware4dgaussian}
Hu Q, Zheng Z, Zhong H,  et~al.
\newblock 4dgc: Rate-aware 4d gaussian compression for efficient streamable
  free-viewpoint video, 2025

\bibitem{girish2024queen}
Girish S, Li T, Mazumdar A,  et~al.
\newblock Queen: Quantized efficient encoding of dynamic gaussians for
  streaming free-viewpoint videos.
\newblock Advances in Neural Information Processing Systems, 2024, 37:
  43435--43467

\bibitem{wu2025swift4d}
Wu J, Peng R, Wang Z,  et~al.
\newblock Swift4d: Adaptive divide-and-conquer gaussian splatting for compact
  and efficient reconstruction of dynamic scene.
\newblock arXiv preprint arXiv:2503.12307, 2025

\bibitem{zheng20254dgcpro}
Zheng Z, Wu Z, Zhong H,  et~al.
\newblock 4dgcpro: Efficient hierarchical 4d gaussian compression for
  progressive volumetric video streaming, 2025

\bibitem{chen2024fast}
Chen Y, Wu Q, Li M,  et~al.
\newblock Fast feedforward 3d gaussian splatting compression.
\newblock arXiv preprint arXiv:2410.08017, 2024

\bibitem{fan2024lightgaussian}
Fan Z, Wang K, Wen K,  et~al.
\newblock Lightgaussian: Unbounded 3d gaussian compression with 15x reduction
  and 200+ fps.
\newblock Advances in neural information processing systems, 2024, 37:
  140138--140158

\bibitem{girish2024eagles}
Girish S, Gupta K,  Shrivastava A.
\newblock Eagles: Efficient accelerated 3d gaussians with lightweight
  encodings.
\newblock In: Proceedings of European Conference on Computer Vision. Springer,
  2024.
\newblock 54--71

\bibitem{ali2024trimming}
Ali M~S, Qamar M, Bae S~H,  et~al.
\newblock Trimming the fat: Efficient compression of 3d gaussian splats through
  pruning.
\newblock arXiv preprint arXiv:2406.18214, 2024

\bibitem{lee2024compact}
Lee J~C, Rho D, Sun X,  et~al.
\newblock Compact 3d gaussian representation for radiance field.
\newblock In: Proceedings of the IEEE/CVF Conference on Computer Vision and
  Pattern Recognition, 2024.
\newblock 21719--21728

\bibitem{wang2024end}
Wang H, Zhu H, He T,  et~al.
\newblock End-to-end rate-distortion optimized 3d gaussian representation.
\newblock In: Proceedings of European Conference on Computer Vision. Springer,
  2024.
\newblock 76--92

\bibitem{niedermayr2024compressed}
Niedermayr S, Stumpfegger J,  Westermann R.
\newblock Compressed 3d gaussian splatting for accelerated novel view
  synthesis.
\newblock In: Proceedings of the IEEE/CVF Conference on Computer Vision and
  Pattern Recognition, 2024.
\newblock 10349--10358

\bibitem{navaneet2023compact3d}
Navaneet K, Meibodi K~P, Koohpayegani S~A,  et~al.
\newblock Compact3d: Compressing gaussian splat radiance field models with
  vector quantization.
\newblock arXiv preprint arXiv:2311.18159, 2023, 4

\bibitem{lu2024scaffold}
Lu T, Yu M, Xu L,  et~al.
\newblock Scaffold-gs: Structured 3d gaussians for view-adaptive rendering.
\newblock In: Proceedings of the IEEE/CVF Conference on Computer Vision and
  Pattern Recognition, 2024.
\newblock 20654--20664

\bibitem{liu2024compgs}
Liu X, Wu X, Zhang P,  et~al.
\newblock Compgs: Efficient 3d scene representation via compressed gaussian
  splatting.
\newblock In: Proceedings of the 32nd ACM International Conference on
  Multimedia, 2024.
\newblock 2936--2944

\bibitem{wu2024implicit}
Wu M,  Tuytelaars T.
\newblock Implicit gaussian splatting with efficient multi-level tri-plane
  representation.
\newblock arXiv preprint arXiv:2408.10041, 2024

\bibitem{lee2025compression}
Lee S, Shu F, Sanchez Y,  et~al.
\newblock Compression of 3d gaussian splatting with optimized feature planes
  and standard video codecs.
\newblock arXiv preprint arXiv:2501.03399, 2025

\bibitem{morgenstern2024compact}
Morgenstern W, Barthel F, Hilsmann A,  et~al.
\newblock Compact 3d scene representation via self-organizing gaussian grids.
\newblock In: Proceedings of European Conference on Computer Vision. Springer,
  2024.
\newblock 18--34

\bibitem{balle2016end}
Ball{\'e} J, Laparra V,  Simoncelli E~P.
\newblock End-to-end optimized image compression.
\newblock arXiv preprint arXiv:1611.01704, 2016

\bibitem{balle2018variational}
Ball{\'e} J, Minnen D, Singh S,  et~al.
\newblock Variational image compression with a scale hyperprior.
\newblock arXiv preprint arXiv:1802.01436, 2018

\bibitem{minnen2018joint}
Minnen D, Ball{\'e} J,  Toderici G~D.
\newblock Joint autoregressive and hierarchical priors for learned image
  compression.
\newblock Advances in neural information processing systems, 2018, 31

\bibitem{cheng2020learned}
Cheng Z, Sun H, Takeuchi M,  et~al.
\newblock Learned image compression with discretized gaussian mixture
  likelihoods and attention modules.
\newblock In: Proceedings of the IEEE/CVF conference on computer vision and
  pattern recognition, 2020.
\newblock 7939--7948

\bibitem{chen2024hac}
Chen Y, Wu Q, Lin W,  et~al.
\newblock Hac: Hash-grid assisted context for 3d gaussian splatting
  compression.
\newblock In: Proceedings of European Conference on Computer Vision. Springer,
  2024.
\newblock 422--438

\bibitem{wang2024contextgs}
Wang Y, Li Z, Guo L,  et~al.
\newblock Contextgs: Compact 3d gaussian splatting with anchor level context
  model.
\newblock Advances in neural information processing systems, 2024, 37:
  51532--51551

\bibitem{chen2025hac++}
Chen Y, Wu Q, Lin W,  et~al.
\newblock Hac++: Towards 100x compression of 3d gaussian splatting.
\newblock arXiv preprint arXiv:2501.12255, 2025

\bibitem{zhan2025cat}
Zhan Y~T, Ho C~Y, Yang H,  et~al.
\newblock Cat-3dgs: A context-adaptive triplane approach to
  rate-distortion-optimized 3dgs compression.
\newblock arXiv preprint arXiv:2503.00357, 2025

\bibitem{liu2024hemgs}
Liu L, Chen Z,  Xu D.
\newblock Hemgs: A hybrid entropy model for 3d gaussian splatting data
  compression.
\newblock arXiv preprint arXiv:2411.18473, 2024

\bibitem{huang2025hierarchical}
Huang H, Huang W, Yang Q,  et~al.
\newblock A hierarchical compression technique for 3d gaussian splatting
  compression.
\newblock In: Proceedings of ICASSP 2025-2025 IEEE International Conference on
  Acoustics, Speech and Signal Processing (ICASSP). IEEE, 2025.
\newblock 1--5

\bibitem{yang2025hybridgs}
Yang Q, Yang L, Van Der~Auwera G,  et~al.
\newblock Hybridgs: High-efficiency gaussian splatting data compression using
  dual-channel sparse representation and point cloud encoder.
\newblock arXiv preprint arXiv:2505.01938, 2025

\bibitem{kim2026atlaslc}
Kim B, Jeon J,  Woo W.
\newblock Atlaslc: Fast codec-ready compression of object-centric 3d gaussian
  splatting.
\newblock arXiv preprint arXiv:2607.26525, 2026

\bibitem{bonn2026saliencymerge}
Fassch T~F, Kall J,  Stachniss C.
\newblock Compact feed-forward 3d gaussians via saliency-guided primitive
  merging.
\newblock arXiv preprint arXiv:2608.10712, 2026

\bibitem{yu2026codecsplat}
Yu P, Jiang R, Zhang Q,  et~al.
\newblock Codecsplat: Ultra-compact latent coding for feed-forward 3d gaussian
  splatting.
\newblock arXiv preprint arXiv:2605.25563, 2026

\bibitem{ye2026gensplatcodec}
Hu Q, Wu Z, Huang L,  et~al.
\newblock Gensplatcodec: Feed-forward gaussian splatting compression via
  one-step diffusion.
\newblock arXiv preprint arXiv:2607.24403, 2026

\bibitem{duan20244d}
Duan Y, Wei F, Dai Q,  et~al.
\newblock 4d-rotor gaussian splatting: towards efficient novel view synthesis
  for dynamic scenes.
\newblock In: Proceedings of ACM SIGGRAPH 2024 Conference Papers, 2024.
\newblock 1--11

\bibitem{lee2024fully}
Lee J, Won C, Jung H,  et~al.
\newblock Fully explicit dynamic gaussian splatting.
\newblock Advances in Neural Information Processing Systems, 2024, 37:
  5384--5409

\bibitem{huang2024sc}
Huang Y~H, Sun Y~T, Yang Z,  et~al.
\newblock Sc-gs: Sparse-controlled gaussian splatting for editable dynamic
  scenes.
\newblock In: Proceedings of the IEEE/CVF conference on computer vision and
  pattern recognition, 2024.
\newblock 4220--4230

\bibitem{lu20243d}
Lu Z, Guo X, Hui L,  et~al.
\newblock 3d geometry-aware deformable gaussian splatting for dynamic view
  synthesis.
\newblock In: Proceedings of the IEEE/CVF Conference on Computer Vision and
  Pattern Recognition, 2024.
\newblock 8900--8910

\bibitem{xu2024grid4d}
Jiawei X, Zexin F, Jian Y,  et~al.
\newblock {Grid4D}: {4D} decomposed hash encoding for high-fidelity dynamic
  gaussian splatting.
\newblock The Thirty-eighth Annual Conference on Neural Information Processing
  Systems, 2024

\bibitem{katsumata2024compact}
Katsumata K, Vo D~M,  Nakayama H.
\newblock A compact dynamic 3d gaussian representation for real-time dynamic
  view synthesis.
\newblock In: Proceedings of European Conference on Computer Vision. Springer,
  2024.
\newblock 394--412

\bibitem{lin2024gaussian}
Lin Y, Dai Z, Zhu S,  et~al.
\newblock Gaussian-flow: 4d reconstruction with dynamic 3d gaussian particle.
\newblock In: Proceedings of the IEEE/CVF Conference on Computer Vision and
  Pattern Recognition, 2024.
\newblock 21136--21145

\bibitem{luiten2024dynamic}
Luiten J, Kopanas G, Leibe B,  et~al.
\newblock Dynamic 3d gaussians: Tracking by persistent dynamic view synthesis.
\newblock In: Proceedings of 2024 International Conference on 3D Vision (3DV).
  IEEE, 2024.
\newblock 800--809

\bibitem{guo2024motion}
Guo Z, Zhou W, Li L,  et~al.
\newblock Motion-aware 3d gaussian splatting for efficient dynamic scene
  reconstruction.
\newblock IEEE Transactions on Circuits and Systems for Video Technology, 2024

\bibitem{liu2024dynamics}
Liu Z, Hu Y, Zhang X,  et~al.
\newblock Dynamics-aware gaussian splatting streaming towards fast on-the-fly
  training for 4d reconstruction.
\newblock arXiv preprint arXiv:2411.14847, 2024

\bibitem{he2024s4d}
He B, Chen Y, Lu G,  et~al.
\newblock S4d: Streaming 4d real-world reconstruction with gaussians and 3d
  control points.
\newblock arXiv preprint arXiv:2408.13036, 2024

\bibitem{gao2024hicom}
Gao Q, Meng J, Wen C,  et~al.
\newblock Hicom: Hierarchical coherent motion for dynamic streamable scenes
  with 3d gaussian splatting.
\newblock Advances in Neural Information Processing Systems, 2024, 37:
  80609--80633

\bibitem{wang2024v}
Wang P, Zhang Z, Wang L,  et~al.
\newblock V\^{} 3: Viewing volumetric videos on mobiles via streamable 2d
  dynamic gaussians.
\newblock ACM Transactions on Graphics (TOG), 2024, 43: 1--13

\bibitem{muller2022instant}
M{\"u}ller T, Evans A, Schied C,  et~al.
\newblock Instant neural graphics primitives with a multiresolution hash
  encoding.
\newblock ACM transactions on graphics (TOG), 2022, 41: 1--15

\bibitem{zhang2024mega}
Zhang X, Liu Z, Zhang Y,  et~al.
\newblock Mega: Memory-efficient 4d gaussian splatting for dynamic scenes.
\newblock arXiv preprint arXiv:2410.13613, 2024

\bibitem{javed2024temporally}
Javed S, Khan A~J, Dumery C,  et~al.
\newblock Temporally compressed 3d gaussian splatting for dynamic scenes.
\newblock British Machine Vision Conference, 2025

\bibitem{cho20244d}
Cho W~O, Cho I, Kim S,  et~al.
\newblock 4d scaffold gaussian splatting for memory efficient dynamic scene
  reconstruction.
\newblock arXiv preprint arXiv:2411.17044, 2024

\bibitem{kwak2025modec}
Kwak S, Kim J, Jeong J~Y,  et~al.
\newblock Modec-gs: Global-to-local motion decomposition and temporal interval
  adjustment for compact dynamic 3d gaussian splatting.
\newblock arXiv preprint arXiv:2501.03714, 2025

\bibitem{streamableFCGS}
Chen Y, Wu Q, Li M,  et~al.
\newblock Feedforward compression of static and streamable 3d gaussian
  splatting.
\newblock IEEE Transactions on Circuits and Systems for Video Technology, 2026,
  pages 1--1

\bibitem{shannon1948mathematical}
Shannon C~E.
\newblock A mathematical theory of communication.
\newblock The Bell system technical journal, 1948, 27: 379--423

\bibitem{li2022neural}
Li T, Slavcheva M, Zollhoefer M,  et~al.
\newblock Neural 3d video synthesis from multi-view video.
\newblock In: Proceedings of the IEEE/CVF conference on computer vision and
  pattern recognition, 2022.
\newblock 5521--5531

\bibitem{fridovich2023k}
Fridovich-Keil S, Meanti G, Warburg F~R,  et~al.
\newblock K-planes: Explicit radiance fields in space, time, and appearance.
\newblock In: Proceedings of the IEEE/CVF Conference on Computer Vision and
  Pattern Recognition, 2023.
\newblock 12479--12488

\bibitem{attal2023hyperreel}
Attal B, Huang J~B, Richardt C,  et~al.
\newblock Hyperreel: High-fidelity 6-dof video with ray-conditioned sampling.
\newblock In: Proceedings of the IEEE/CVF Conference on Computer Vision and
  Pattern Recognition, 2023.
\newblock 16610--16620

\bibitem{song2023nerfplayer}
Song L, Chen A, Li Z,  et~al.
\newblock Nerfplayer: A streamable dynamic scene representation with decomposed
  neural radiance fields.
\newblock IEEE Transactions on Visualization and Computer Graphics, 2023, 29:
  2732--2742

\bibitem{li2022streaming}
Li L, Shen Z, Wang Z,  et~al.
\newblock Streaming radiance fields for 3d video synthesis.
\newblock Advances in Neural Information Processing Systems, 2022, 35:
  13485--13498

\bibitem{wang2023neural}
Wang L, Hu Q, He Q,  et~al.
\newblock Neural residual radiance fields for streamably free-viewpoint videos.
\newblock In: Proceedings of the IEEE/CVF Conference on Computer Vision and
  Pattern Recognition, 2023.
\newblock 76--87

\bibitem{wu2024tetrirf}
Wu M, Wang Z, Kouros G,  et~al.
\newblock Tetrirf: Temporal tri-plane radiance fields for efficient
  free-viewpoint video.
\newblock In: Proceedings of the IEEE/CVF conference on computer vision and
  pattern recognition, 2024.
\newblock 6487--6496

\bibitem{zhang2025d}
Zhang W, Zhao Y, Wang Q,  et~al.
\newblock D-fcgs: Feedforward compression of dynamic gaussian splatting for
  free-viewpoint videos.
\newblock The 40th Annual AAAI Conference on Artificial Intelligence, January
  20-27, 2026, Singapore, 2025

\bibitem{yang2025widerange4d}
Yang L, Zhu K, Tian J,  et~al.
\newblock Widerange4d: Enabling high-quality 4d reconstruction with wide-range
  movements and scenes.
\newblock arXiv preprint arXiv:2503.13435, 2025

\bibitem{broxton2020immersive}
Broxton M, Flynn J, Overbeck R,  et~al.
\newblock Immersive light field video with a layered mesh representation.
\newblock ACM Transactions on Graphics (TOG), 2020, 39: 86--1

\bibitem{wang2004image}
Wang Z, Bovik A~C, Sheikh H~R,  et~al.
\newblock Image quality assessment: from error visibility to structural
  similarity.
\newblock IEEE transactions on image processing, 2004, 13: 600--612

\bibitem{chu2020learning}
Chu M, Xie Y, Mayer J,  et~al.
\newblock Learning temporal coherence via self-supervision for gan-based video
  generation.
\newblock ACM Transactions on Graphics (TOG), 2020, 39: 75--1

\bibitem{sabater2017dataset}
Sabater N, Boisson G, Vandame B,  et~al.
\newblock Dataset and pipeline for multi-view light-field video.
\newblock In: Proceedings of the IEEE conference on computer vision and pattern
  recognition Workshops, 2017.
\newblock 30--40

\end{thebibliography}

\end{document}